\documentclass[astrosymb, twocolumn]{aastex701}
\usepackage{comment}
\usepackage{physics}
\usepackage{standalone}
\usepackage[capitalize, noabbrev]{cleveref}
\usepackage{tikz}
\usetikzlibrary{decorations.pathmorphing, patterns, shapes.geometric, positioning}
\usepackage{tabularray}
\def\half{\frac{1}{2}}
\def\third{\frac{1}{3}}
\def\kB{k_\text{B}}
\def\kps{\kappa_\text{scat}}

\def\kpl{\kappa_\text{line}}

\def\Halpha{\mathrm{H}\alpha}
\def\Hbeta{\mathrm{H}\beta}

\def\Pabeta{\mathrm{Pa}\beta}

\def\kms{\,{\rm\frac{km}{s}}}
\newcommand{\parfrac}[2]{\left(\frac{#1}{#2}\right)}

\begin{document}

\title{Constraining the Geometry of Little Red Dots from their Scattering-Broadened Emission Lines}

\author[orcid=0000-0003-4105-3443]{Elisha Modelevsky}
\affiliation{Racah Institute of Physics, The Hebrew University, 91904, Jerusalem, Israel}
\email[show]{elisha.modelevsky@mail.huji.ac.il}

\author[orcid=0000-0002-1084-3656]{Re'em Sari} 
\affiliation{Racah Institute of Physics, The Hebrew University, 91904, Jerusalem, Israel}
\email{sari@phys.huji.ac.il}

\author[orcid=0000-0001-9185-5044]{Eliot Quataert} 
\affiliation{Department of Astrophysical Sciences, Princeton University, 4 Ivy Lane, Princeton, NJ 08540, USA}
\email{quataert@princeton.edu}

\begin{abstract}

The broad Balmer emission lines (\(\text{FWHM} \sim 1000\text{--}3000\;{\rm km\;s^{-1}}\)) of JWST's ``Little Red Dots'' (LRDs) are widely attributed to thermal electron (Thomson) scattering in dense gas envelopes around accreting black holes.
We systematically compare three basic scattering geometries---backlit, reflection, and intrinsic formation---and show that each exhibits distinct spectral signatures and observational challenges.
\textbf{(1)}~Backlit: a narrow line, transmitted through an external scattering screen, acquires an exponential profile \(e^{-|v|/w}\) with a width \(w\sim0.8\tau v_e\) (where \(v_e\) is the electron thermal speed and \(\tau\) is the scattering optical depth);
matching observed LRD widths requires fine-tuning the optical depth to \( 1 \lesssim \tau \lesssim 3 \).
\textbf{(2)}~Reflection off an optically thick scattering medium avoids the fine-tuning of \(\tau\), producing FWHMs of \(\sim 3 v_e\) with \(v^{-2}\) wings, and potentially imprinting strong, frequency-dependent linear polarization.
In both extrinsic geometries (backlit and reflection), the source must be intrinsically X-ray weak, identical profiles are predicted across all hydrogen transitions (at odds with some observations), and wing symmetry is hard to reconcile with observed outflow velocities.
\textbf{(3)}~Intrinsic line formation within an optically thick photosphere produces FWHMs of a few \(v_e\) in a broken power-law profile rather than an exponential, naturally preserves wing symmetry in outflows, allows transition-dependent line shapes, and completely obscures internal X-rays.
Thus, current observations which find a limited range of line widths, wing symmetry, profile differences across hydrogen transitions in the same LRD, and X-ray non-detections favor the geometry of intrinsic line formation.


\end{abstract}

\keywords{\uat{Active galactic nuclei}{16} --- \uat{High-redshift galaxies}{734} --- \uat{Radiative transfer}{1335}}

\section{Introduction} 

The discovery of ``Little Red Dots'' (LRDs) by JWST is one of the most intriguing developments in the study of the high-redshift ($z \sim 3\text{--}9$) universe \citep{Kocevski2023, Greene2024, Matthee2024, Labbe2025, Taylor2025}.
LRDs are characterized by compact morphologies ($r_e \lesssim 10~\text{pc}$; \citealt{Judez2026, Furtak2023}), high bolometric luminosities ($L \sim 10^{44}~{\rm erg~s^{-1}}$; \citealt{Akins2025, Greene2026}), a distinctive V-shaped spectral energy distribution with an inflection point near the Balmer limit \citep{Setton2025}, and a red optical continuum consistent with a $3000\text{--}6000\text{ K}$ blackbody \citep{deGraaff2025correlations}.
A defining hallmark of LRD spectra is their broad ($\text{FWHM} \sim 1000\text{--}3000\kms$) and luminous Balmer emission lines, with $\Halpha$ alone frequently accounting for $\sim 10\%$ of the bolometric luminosity \citep{Matthee2024, Greene2024, Furtak2024_Nature, deGraaff2025census}.
Understanding LRDs is particularly interesting given their high cosmic abundance (roughly $1\%$ of the galaxy population at $z \sim 4$; \citealt{Kokorev2024, Kocevski2025, Ma2026, Lin2026_LRD2}), which suggests they are a major phase in the early growth of supermassive black holes (SMBHs).

Despite these AGN-like features, LRDs lack strong X-ray \citep{Ananna2024, Yue2024, Maiolino2025_Xray, Sacchi2025}, mid/far-infrared \citep{PerezGonzalez2024_MIRI, Casey2024, Williams2024_ALMA, Casey2025, Akins2025, Setton2025_dust}, and radio emission \citep{Gloudenmans2025, Perger2025, Mazzolari2026}.
The weak infrared emission rules out heavy dust obscuration, motivating leading models in which an accreting massive black hole is instead embedded within a dense, Compton-thick gas envelope \citep{InayoshiMaiolino2025, Liu2025, deGraaff2025_TheCliff, Ji2025, Naidu2026, Rusakov2026} or forms an exotic quasi-star or supermassive star structure \citep{Kido2025, Begelman2026, NandalLoeb2026}.
An alternative class of models attributes LRDs purely to compact, dusty starbursts \citep{Barro2024, Dekel2026, Chisholm2026, PerezGonzalez2026}, though energetic arguments challenge whether nuclear burning alone can sustain their high luminosities over the lifetime of the population.

The origin of the broad Balmer lines is central to this debate.
Depending on the underlying model, the line widths have been attributed to bulk Keplerian motion in a standard or stratified AGN broad-line region \citep{Harikane2023, Maiolino2024, Brazzini2025_antiThomson, Juodzbalis2026_directmass, Scholtz2026}, stellar winds and supernova-driven outflows in compact starbursts \citep{PerezGonzalez2026, Chisholm2026}, or thermal electron (Thomson) scattering within a dense ionized gas envelope \citep{Rusakov2026, Chang2026}.
In the dense gas envelopes favored by X-ray non-detections (\(N_{\rm H} \gtrsim 10^{25}\,{\rm cm^{-2}}\); \citealt{Sacchi2025, Sneppen2026_quenching}) and blackbody luminosity radii \(R \sim 10^{16}~{\rm cm} \parfrac{L}{10^{44}\,{\rm\frac{erg}{s}}}^\half \parfrac{T}{6000\,\text{K}}^{-2}\), hydrogen is partially ionized such that Thomson scattering dominates the continuum opacity while line photons undergo repeated Doppler shifts of order the electron thermal speed, \( v_e = \sqrt{2 \kB T / m_e} = 430\kms (T/6000\,\text{K})^\half \) \citep{Modelevsky2026}.
Throughout this paper, we express spectral profiles in terms of both the physical velocity offset \(v = c \Delta \nu / \nu_0\) and the dimensionless frequency shift \(x = v / v_e\).

\begin{figure*}
    \centering
    \includegraphics[width=0.85\textwidth]{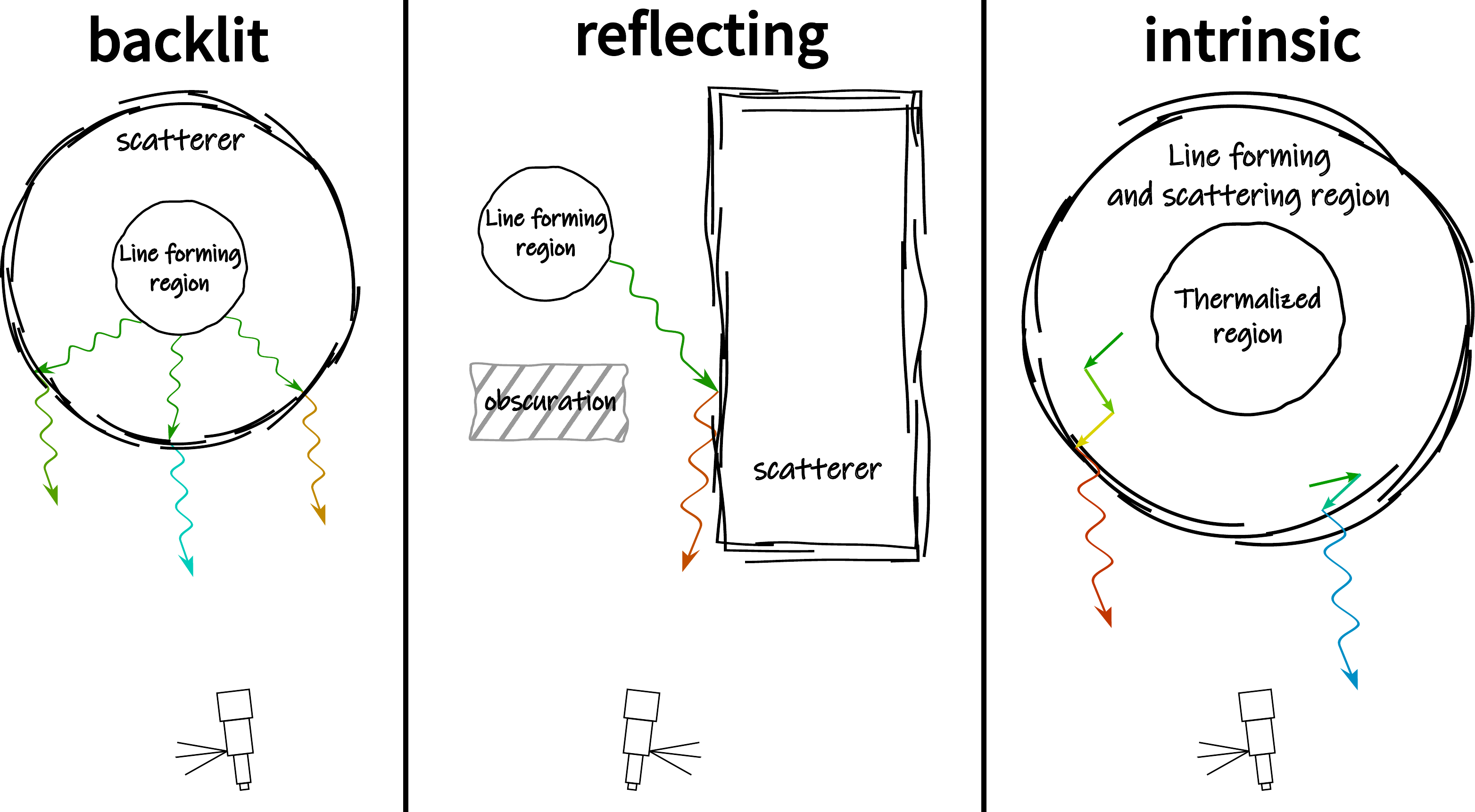}
    \caption{Schematic representation of backlit, reflected, and intrinsic line formation.
    \emph{Backlit}: the line is created in one region, and then passes through a scattering medium that broadens it.
    \emph{Reflected}: the line is created in one region, but is not directly visible to the observer, and is seen only after being scattered back by a scattering medium.
    \emph{Intrinsic}: the line is created and broadened in the same scattering medium.
    The intrinsic scenario is the simplest, requiring a single object to produce the line shape.
    }
    \label{fig:geom_schematic}
\end{figure*}

Here we show that the viability of Thomson broadening in LRDs depends critically on the geometry of the line-forming and scattering regions.
We analyze the three basic geometries: backlit, reflected, and intrinsic (Sections~\ref{sec:backlit}--\ref{sec:intermediate}, \cref{fig:geom_schematic}), test them against LRD observations (Section~\ref{sec:constraints}), and summarize our conclusions in Section~\ref{sec:summary}.

Throughout this work, we restrict our analysis to smooth media;
we do not treat clumpy multi-phase gas distributions, as considered by \citet{Chang2026_multiphase}.

\section{Backlit geometry}
\label{sec:backlit}

In a backlit geometry, a scattering screen lies between the observer and a central line-forming region (typically an AGN), broadening the line via repeated Thomson scatterings.
Proposed for LRDs by \citet{Rusakov2026}, motivated by the good exponential fits to the \(\Halpha\) line profiles, this model has been widely used both to fit the Balmer broad lines \citep{Kokorev2026,Matthee2026,Davis2026} and, implicitly, in arguments against Thomson broadening \citep{Brazzini2025_antiThomson,Scholtz2026}.

\citet{Laor2006} showed analytically that an optically thin (\(\tau \ll 1\)) scattering screen produces an exponential line profile \(e^{-\frac{|v|}{w}}\) with an exponential width \(w \sim \frac{v_e}{\sqrt{\log (\tau^{-1})}}\).
Numerical investigations have confirmed that exponential profiles appear for arbitrary \(\tau\) \citep{Chugai2001, Rusakov2026, Chang2026}.
\citet{Modelevsky2026} provided a physical argument for this behavior, and for the numerically observed linear relation \( w \sim v_e \tau\) at \(\tau \gg 1\).
The precise values of \(w\) and the FWHM as a function of \(\tau\) depend on the assumed geometry.

\begin{figure}
    \centering
    \includegraphics[width=\linewidth]{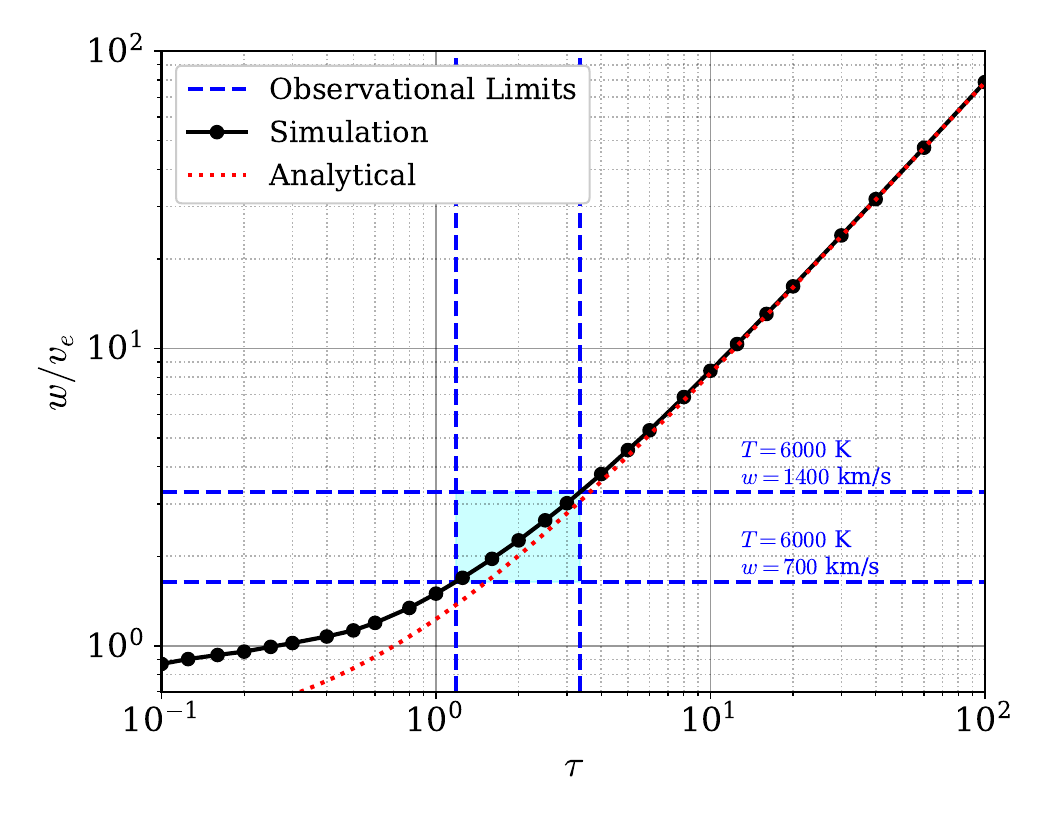}
    \caption{
        Exponential width \(w\) in units of \(v_e = \sqrt\frac{2 \kB T}{m_e}\) as a function of scattering optical depth \(\tau\).
        Black dots are calculated by fitting \(e^{-|v|/w}\) profiles to Monte Carlo simulations of a spherical shell around a central point source.
        The red dotted line is equation~\eqref{eq:linear_shell_expw}, valid for \(\tau\gg1\).
        The horizontal dashed blue lines mark the observed lower and upper limits of LRD \(\Halpha\) exponential widths, \( w \approx 700\text{--}1400 \kms\) \citep{Rusakov2026, Matthee2026}, assuming \(T=6000\;\text{K}\) and \(v_e = 430\kms\).
        The vertical dashed blue lines and shaded region highlight the resulting allowed range of optical depths, \( 1.2 < \tau < 3.3 \).
    }
    \label{fig:expw}
\end{figure}

If the scatterer is a thin spherical shell with radial optical depth \(\tau\gg1\) around a small central line source \citep[as in][]{Rusakov2026}, then we can analytically show that the exponential decay width is (see Appendix~\ref{sec:backlit_width_and_FWHM})
\begin{equation}
\label{eq:linear_shell_expw}
    w \approx \left(190 + 330 \tau \right)\kms \left(\frac{T}{6000\,\text{K}}\right)^{1/2} ~.
\end{equation}
Characterizing backlit lines by their exponential width \(w\) rather than the full width at half-maximum (FWHM) is preferable, because \(w\) is measured directly from the broad wings and is insensitive to the shape of the core and to narrow-line contamination.
Note that observational studies fitting a pure exponential kernel \(e^{-|v|/w}\) typically report the exponential FWHM, \(\text{FWHM}_\text{exp} = 2\log(2)\,w \approx 1.39\,w\) \citep{Rusakov2026, Matthee2026}.
\Cref{fig:expw} shows numerical results for the exponential width \(w\) of the broadened line as a function of optical depth for a thin spherical shell geometry.

\section{Reflection geometry}
\label{sec:reflect}

In a reflection geometry, the line forming region is obscured from direct view and seen only after scattering off an external medium.
While a finite optical depth \(\tau\) still yields exponential far wings of width \(w \sim v_e \tau \) \citep{Modelevsky2026}, the inner \(|v| < v_e \tau\) (\(|x| < \tau\)) profile is largely unaffected by \(\tau\), making Thomson-thick reflection insensitive to electron column density.

Under the assumption of isotropic scattering, the reflected spectrum is
\begin{equation}
    F(x) = \sum_{n=1}^\infty p_n \psi_n(x) ~,
\end{equation}
where \(p_n\) is the exit probability after exactly \(n\) scatterings, and \(\psi_n(x)\) is the spectrum of photons that have been scattered \(n\) times.
For large \(n\), \(p_n \sim n^{-\frac{3}{2}}\) \citep{LightmanRybicki1980_reflection} and \(\psi_n(x) = \frac{e^{-\frac{x^2}{2n}}}{\sqrt{2\pi n}}\), giving (via the Euler-Maclaurin formula) the line profile
\begin{equation}
    F(x) \sim \sum_{n=1}^\infty \frac{e^{-\frac{x^2}{2n}}}{n^2}
    \approx \frac{2}{x^2} \left( 1 - e^{-\frac{x^2}{2}} \right) + \half e^{-\frac{x^2}{2}} ~.
\end{equation}
This is a flat core of width \(\sim 1\), and \(x^{-2}\) wings.
The exact shape of the core depends strongly on photons that escape after few scatterings, where the \(n \gg 1\) approximations do not hold well.

\begin{figure*}
    \centering
    \includegraphics[width=\textwidth]{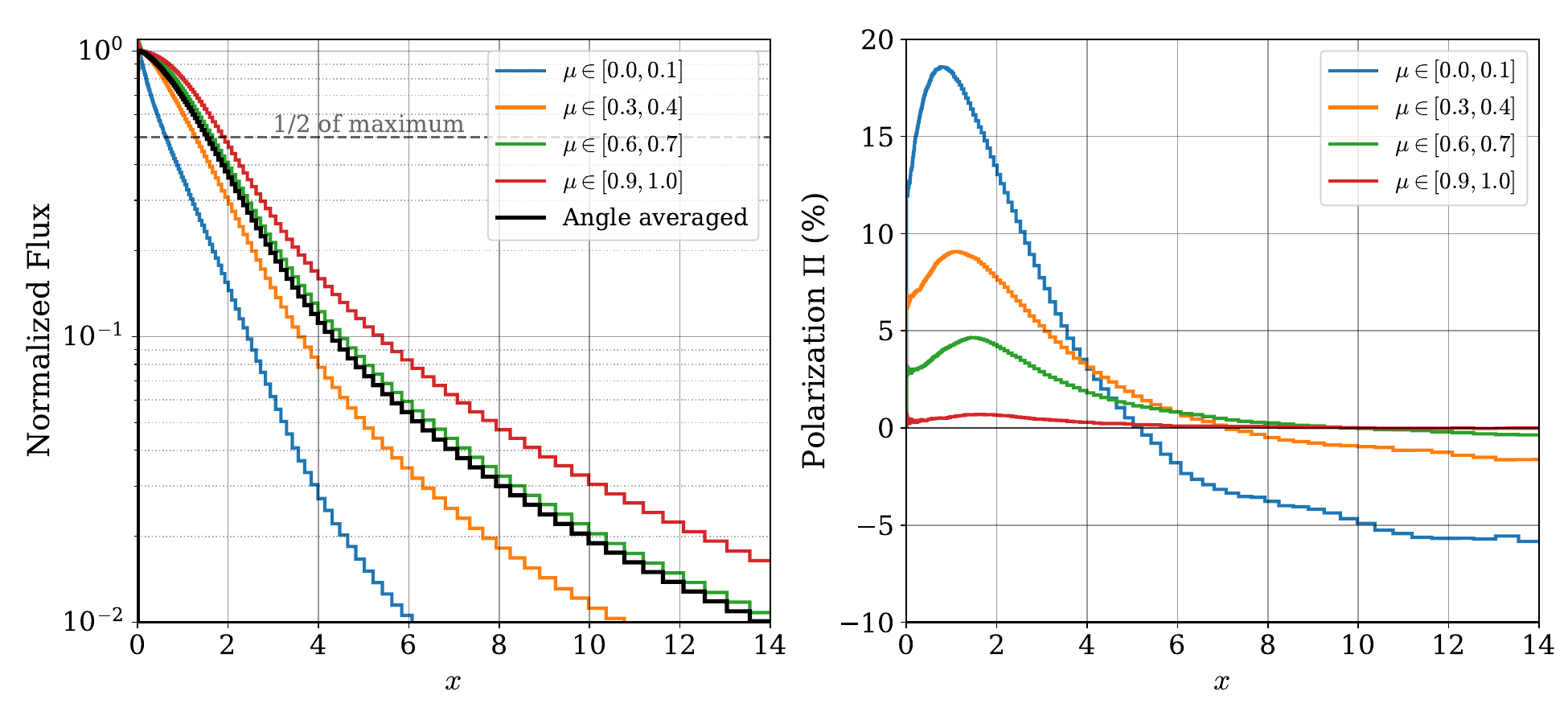}
    \caption{
        Line flux (left) and linear polarization (right) as functions of dimensionless frequency shift \( x = \frac{\Delta \nu / \nu_0}{v_e / c} \).
        The configuration is an isotropic point source next to a reflecting planar surface, from a Monte Carlo simulation of a slab with optical depth \(\tau = 50\).
        Colored curves show different viewing angles (\(\mu = \cos\theta\)), and the black curve is the angle-integrated flux.
        All flux curves are normalized to 1 at \(x=0\), with the dashed gray line marking half-maximum.
        The linear polarization is defined as \( \Pi = \frac{I_\perp - I_\parallel}{I_\perp + I_\parallel} \), where \(I_\perp\) is the intensity of polarization normal to the surface, and \(I_\parallel\) is parallel to the surface.
    }
    \label{fig:reflected_shape_and_polarization}
\end{figure*}

As a simple geometrical setup, we simulated an isotropic point source for the line (uniform incident angle cosine \(\mu\)).
\Cref{fig:reflected_shape_and_polarization} shows the reflected line shape for different viewing angles.
Edge-on views (small \(\mu\)) sample grazing, few-scattered photons, resulting in a steeper line core (see the single-scattering spectrum in \citealt{HuangChevalier2018}).
Face-on views (\(\mu \approx 1\)) sample multiply scattered photons, giving a flatter core and a broader line.

Depending on the viewing angle, the FWHM is between \([2\text{--}4] \, v_e\).
A roughly fitting approximation for the FWHM as a function of viewing angle is
\begin{equation}
    \text{FWHM} \approx 2(1+\mu) \sqrt\frac{2 \kB T}{m_e} = 1100\kms (1+\mu) T_4^\half
    ~,
\end{equation}
where \(T_4 = \frac{T}{10^4\;{\rm K}}\).
To span the observed LRD \(\Halpha\) FWHMs, \(800\text{--}3000\kms\) \citep{Hviding2025}, electron temperatures across LRDs need to be in the range \((0.5\text{--}2.5)\times10^4\;{\rm K}\).

\subsection{Polarization}

Reflection geometry may produce a measurable polarization signature.
To illustrate this, we assume the following geometry:
an isotropic point source, situated next to a semi-infinite, uniform scattering medium with a planar surface.
The viewing angle \(\theta\) is defined relative to the plane's normal.

By symmetry, face-on viewing \(\theta=0\) is unpolarized.
For edge-on angles \(\theta \approx \frac{\pi}{2}\), to reach the observer parallel to the surface, the photon must have scattered very close to the surface.
For such shallow scattering, the incident photon must have also been grazing the surface.
Such an in-plane scattering produces an intensity polarized perpendicular to the plane that is twice as strong as the parallel component \citep{SunyaevTitarchuk1985}.
This yields a linear polarization of \(\Pi = \frac{I_\perp - I_\parallel}{I_\perp + I_\parallel} = \third\) in the single-scattering dominated core \(x \lesssim 1\).

For a grazing single scattering, polarization varies with \(x\):
forward scattering (\(x\approx0\)) and backscattering \(\left\langle \Delta x^2 \right\rangle = 2\) are unpolarized,
whereas right-angle scattering \(\left\langle \Delta x^2 \right\rangle = 1\) is 100\% polarized in the plane-perpendicular direction, producing peak positive polarization at \(x\approx1\).
In contrast, the \(x \gg 1\) wings are dominated by multiply-scattered photons, which approach plane-parallel polarization of \(\Pi \approx -11.7\%\) in the edge-on limit \citep{Chandrasekhar1960}.

The transition from positive polarization at the line core to negative polarization at the wings is shown in \cref{fig:reflected_shape_and_polarization}.
Polarization is stronger the more edge-on the viewing angle is, and the positive polarization region is wider (in terms of frequency offset \(x\)) for more face-on viewing angles.
Maximal polarization is at \(x\approx1\), as expected.

\section{Intrinsic geometry}
\label{sec:intrinsic}

Lines can form within the scattering medium whenever the continuum opacity is much smaller than both the line and Thomson scattering opacities.
This scenario divides into two regimes based on how the line opacity compares to the scattering opacity.
The \(\kpl \gg \kps\) limit, which we hereafter call the \emph{saturated line regime}, was described by \citet{Modelevsky2026}.
This is the likely regime for LRD photospheres, with temperatures of \(4000\text{--}6000\)~K and densities of \(10^8\text{--}10^{12}~{\rm cm^{-3}}\).
The \(\kpl \ll \kps\) limit, which we call the \emph{unsaturated line regime}, is more relevant for line formation in environments such as TDEs \citep{RothKasen2018} and interacting SNe \citep{Chugai2001,HuangChevalier2018}.

Assuming LTE (Saha equilibrium and thermal excitation populations) to calculate opacities simply, the critical electron density at which \(\kpl = \kps\) for the \(\Halpha\) line is
\begin{equation}
\label{eq:critical_ne_Halpha}
    n_e^\text{crit}(\Halpha) = 10^7\,{\rm cm^{-3}} \parfrac{T}{10^4\,\text{K}}^2 e^{ 4\left( 1 - \frac{10^4\,\text{K}}{T} \right) } ~.
\end{equation}

\subsection{Saturated line regime}

In the saturated regime (\(\kappa_\text{cont} \ll \kps \ll \kpl \); \citealt{Modelevsky2026}), continuum emission is diluted by \(\sqrt\frac{\kappa_\text{cont}}{\kappa_\text{scat}} \ll 1\) compared to a blackbody, while the optically thick line is undiluted.
Throughout the photosphere, photons leak out of the line core via Thomson scattering, and then random walk out of the medium, broadening the line.

A planar, isothermal photosphere with LTE atomic populations yields a logarithmic plateau core up to a few \(v_e\), and transitions into a \(v^{-1}\) wing due to line re-absorption.
A radially extended photosphere and non-LTE populations create a steeper line profile, which can be roughly modeled as a broken power-law.

The shape of the intrinsically-formed line is not sensitive to the total optical depth as long as \( \tau \gg \sqrt\frac{\kappa_\text{scat}}{\kappa_\text{cont}}\).
The shape is determined by the gas temperature and density profiles.

\subsection{Unsaturated line regime}

When \(\kappa_\text{cont} \ll \kpl \ll \kps\), every line photon created starts a random walk in the scattering medium, so the line source spatial distribution follows the local photon production rate.
\(\kpl \ll \kps\) implies a high ionization fraction, so typically the line source would be the radiative cascade following a recombination, with volumetric line production rate \(\propto n_e n_p\) where \(n_e\) and \(n_p\) are the free electron and free proton number densities.
In a highly ionized gas of mostly hydrogen, \(n_p \approx n_e\).

In a coasting wind with \(n_e \sim r^{-2}\) \citep{HuangChevalier2018}, the production rate per spherical shell is \(\sim n_e^2 r^2 \dd{r} \sim n_e r^2 \dd{\tau} \sim \dd{\tau}\), i.e., uniform in Thomson optical depth (solved analytically in Appendix~\ref{sec:int_uniform}).

\section{Intermediate geometries}
\label{sec:intermediate}

Realistic configurations can be a mix of the three idealized limits above.
To classify such intermediate cases, consider a line source distributed across Thomson optical depths \(\tau_\text{min} < \tau < \tau_\text{max}\), embedded within a medium of effective scattering depth \(\tau_\text{eff} \equiv \min\left(\tau_\text{tot},\, \sqrt{\kappa_\text{scat}/\kappa_\text{cont}}\right)\), set either by the medium's physical extent \(\tau_\text{tot}\) or by the thermalization depth at which continuum absorption terminates the random walk.
Reaching a dimensionless frequency offset \(x = v/v_e\) requires scattering over an optical depth \(\tau \sim x\).
The emergent line profile at offset \(x\) is therefore governed by how \(|x|\) compares to \(\tau_\text{min}\), \(\tau_\text{max}\), and \(\tau_\text{eff}\).

For small shifts \(|x| \lesssim \tau_\text{min}\), every photon must cross the foreground screen of depth \(\tau_\text{min}\), undergoing at least \(\sim \tau_\text{min}^2\) scatterings and erasing any narrow or logarithmic core structure into a flattened core of width \(\gtrsim \tau_\text{min} v_e\).
At intermediate shifts \(\tau_\text{min} \lesssim |x| \lesssim \min(\tau_\text{max}, \tau_\text{eff})\), photons emerge from source depths \(\tau \sim |x|\) and exhibit intrinsic-like behavior --- a power-law profile according to the spatial source distribution and the probability of line re-absorption.

At larger shifts \(|x| \gtrsim \tau_\text{max}\), the behavior depends on whether or not the line source extends beyond the effective depth.
If \(\tau_\text{max}<\tau_\text{eff}\), then the \(\tau_\text{max}<\tau<\tau_\text{eff}\) region acts as a reflective scatterer, producing an \(x^{-2}\) power-law for
\( \tau_\text{max} \lesssim |x| \lesssim \tau_\text{eff} \).
At \(|x| \gtrsim \tau_\text{eff}\) the line begins exponential decay with width \(\tau_\text{eff} v_e\).
If \(\tau_\text{max}>\tau_\text{eff}\), the exponential decay starts right away, without an intermediate reflection-like region.

The three basic geometries are recovered as limiting cases of these scales:
pure backlit corresponds to \(\tau_\text{min} \approx \tau_\text{max} \approx \tau_\text{eff}\), reflection to \(\tau_\text{min} \approx \tau_\text{max} \lesssim 1 \ll \tau_\text{eff}\), and deep intrinsic formation to \(\tau_\text{min} \lesssim 1\) with \(\tau_\text{max} \gtrsim \tau_\text{eff} \gg 1\).

\section{Constraints on geometry from LRD observations}
\label{sec:constraints}

\subsection{The fine-tuning problem in backlit geometries}
\label{sec:backlit_finetune}

For a backlit scattering screen to explain LRD \(\Halpha\) line shapes, its optical depth must fall within a remarkably narrow range.
When \(\tau < 1\), most of the incident photons are not scattered at all, leaving the narrow line prominent over the scattered component.
This lower bound is essentially the defining criterion of LRDs;
objects with \(\tau < 1\) are instead identified as LBDs (Little Blue Dots) \citep{Brazzini2026_LBD,Sneppen2026_LBD} or regular AGN.

There is also an upper bound on the optical depth \(\tau\).
The exponential width \(w\) of a line transmitted through the scatterer grows linearly with \(\tau\) (equation~\ref{eq:linear_shell_expw}), yet observations show a remarkably narrow distribution of \(\Halpha\) exponential widths across LRDs, \( w \approx 700\text{--}1400 \kms\) \citep{Rusakov2026, Matthee2026}.
For a thin spherical shell scatterer geometry with temperature \(T=6000\,\text{K}\), this translates to
\begin{equation}
    1 \lesssim \tau \lesssim 3
    \implies 
    1.5 \lesssim \frac{N_e}{10^{24}\,{\rm cm^{-2}}} \lesssim 5
    ~.
\end{equation}

No known mechanism naturally regulates and caps the column density of free electrons to this narrow range.
Lacking such an explanation, configurations with \(N_e > 10^{25}\,{\rm cm^{-2}}\) (well within the total \(N_{\rm H}\) distribution of Seyfert galaxies' AGN; \citealt{Risaliti1999}) should exist, yet no LRDs with correspondingly broader emission lines are observed.
We thus argue that the backlit-type line broadening models require fine-tuning and are unlikely to actually describe the diverse population of LRDs.
The same argument holds for intrinsic line formation when the optical depth is moderate and no thermalization layer exists.
An intermediate geometry with a buried source \(\tau_\text{min} \gg 1\) (see Section~\ref{sec:intermediate}) also suffers from the same column-density fine-tuning problem as backlit models, because the line width is at least \(\tau_\text{min} v_e\).

\subsection{Hydrogen line profile differences}

\citet{Brazzini2025_antiThomson} demonstrated, for the \(z=2.26\) LRD GN-28074, that \(\Halpha\), \(\Hbeta\) and \(\Pabeta\) have different exponential widths, arguing against Thomson broadening.
However, this rules out only extrinsic scattering geometries, where all the lines are broadened in the same way.
It does not rule out intrinsic geometries, where the spatial source function can vary between different hydrogen lines.
\citet{Matthee2026} similarly find consistently broader exponential widths for \(\Hbeta\) than for \(\Halpha\), strengthening the case for intrinsic geometries across the LRD population.

\subsection{Spectro-polarimetry}

JWST does not have polarimetry capabilities.
Recently, \citet{DEugenio2026_polarized} have used VLT/FORS2 to measure the polarization of a local \(z=0.1\) LRD analog \citep{Lin2026_Local}, showing a \(\sim1.5\%\) polarization for the continuum and \(\sim0.6\%\) polarization for the \(\Halpha\) line, with a significant angle between the polarization directions (\(\sim50^\circ\)).
These relatively low polarization values imply either a weakly non-spherical geometry, or a face-on view of an asymmetric configuration as in \citet{Madau2026} or in the reflection configuration described in Section~\ref{sec:reflect}.
For a definitive test of these options, spectro-polarimetry statistics are required, as they will probe more viewing angles.

\subsection{Line wings symmetry}
\label{subsec:wing_sym}

The broad hydrogen line wings (\(|v| \gtrsim 1000\kms\)) in LRDs are symmetric between the blue and red wings \citep{Rusakov2026, Matthee2026}.
The observation of blueshifted absorption features in some LRDs implies outflows of \(v_\text{out}\lesssim500\kms\) \citep{Matthee2024, Juodzbalis2024, Wang2025, Torralba2026, Davis2026, JuodzbalisAbsorption2026, DEugenio2026_absorption} -- comparable to the electron thermal speed \(v_e = 430\kms \parfrac{T}{6000\text{ K}}^\half\).
An outflowing Thomson scattering medium creates asymmetric wings, with a steeper blue wing due to the positive \(\vec\nabla \cdot\vec{v}\) biasing scatterings towards the red \citep{Auer1972, Chang2026}.
To explain the symmetry despite this effect, some models have invoked a non-spherical geometry containing both outflows and inflows \citep{Sneppen2026_simulation, Kaaz2026}.

Even if \(v_\text{out}\) is comparable to \(v_e\), the broadened line shape is not necessarily asymmetric.
In what follows, we assume that the line-absorbing region is external to the Thomson scattering region, and both are outflowing with similar velocities\footnote{Symmetric lines could also arise if the Thomson scattering region is static, with the outflow accelerating outside it (between \(\tau_\text{T}=1\) and \(\tau_\text{line}=1\)).}.
The redward bias (``drift'') \(v_\text{d}\) of a single Thomson scattering is roughly
\begin{equation}
    v_\text{d} \sim -\ell_\text{T} \vec\nabla\cdot\vec{v} \sim -\frac{\Delta R}{R} \frac{v_\text{out}}{\tau} ~,
\end{equation}
where \(\ell_\text{T}\) is the Thomson mean free path, \(R\) is the physical radius of the flow (such that \(\vec\nabla\cdot\vec{v} \sim \frac{v_\text{out}}{R}\)), \(\Delta R\) is the radial extent of the Thomson scattering medium and \(\tau = \frac{\Delta R}{\ell_\text{T}}\) is its optical depth.
To reach a given velocity offset \(v\) requires \(n\sim\parfrac{v}{v_e}^2\) Thomson scatterings, giving a cumulative drift \(n v_\text{d}\).
Requiring \(n |v_\text{d}| \ll |v|\) translates to 
\begin{equation}
\label{eq:symmetric_wings_cond}
\begin{split}
    \frac{\tau R}{\Delta R} & \gg \frac{v_\text{out} |v|}{v_e^2} \\
    &= 3 \parfrac{T}{6000\,\text{K}}^{-1} \parfrac{v_\text{out}}{300\kms} \parfrac{|v|}{2000\kms} ~,
\end{split}
\end{equation}
evaluated at a representative wing velocity \(|v| = 2000\kms\) where red-blue symmetry is observed.
Thus, radially extended (\(\Delta R \sim R\)) and moderately Thomson-thick scattering media (\(1\lesssim\tau\lesssim3\)) exhibit asymmetric wings when the outflow speed is \(v_\text{out} \approx 300\kms\), such as in \citet{Sneppen2026_simulation} and \citet{Kaaz2026}.
See Appendix~\ref{sec:outflow_example} for an explicit example of asymmetric lines and the application of equation~\eqref{eq:symmetric_wings_cond}.

The observation of symmetric lines favors optically thick and radially thin geometries.
In a backlit geometry, as discussed in Section~\ref{sec:backlit_finetune}, the optical depth cannot be too large -- so the condition in equation~\eqref{eq:symmetric_wings_cond} can be satisfied only for radially thin configurations, which do not seem plausible.
Note that a geometrically thin shell around an empty cavity still acts as a radially extended medium (\(\Delta R \sim R\)), because photons freely traverse the central cavity of radius \(R\) between scatterings.
An optically thick intrinsic geometry, such as the quasi-star model \citep{Begelman2026}, naturally satisfies the condition in equation~\eqref{eq:symmetric_wings_cond}.

However, a radially thin \(\tau \gg 1\) intrinsic line-forming photosphere produces a very shallow line profile (logarithmic plateau core with \(v^{-1}\) wings) under the assumption of LTE level populations, inconsistent with LRD observations \citep{Modelevsky2026}.
Non-LTE effects could resolve this;
line trapping and the photoionization/recombination balance drive the \(n=3\) level population above its LTE value, creating a stronger \(\Halpha\) line source at lower \(\tau\), steepening the line profile \citep{Kaaz2026, Liu2026, Martins2026}.
Self-consistent non-LTE modeling of optically thick, scattering-dominated photospheres is therefore essential to establish the viability of intrinsic line formation in LRDs.

In a reflection geometry, the scattering surface is offset from the line of sight to the central engine and need not coincide with the outflowing absorber, leaving wing symmetry dependent on the outflow/reflector arrangement.

\subsection{X-ray attenuation}

A hallmark of LRDs is their X-ray faintness \citep{Ananna2024, Yue2024, Maiolino2025_Xray, Sacchi2025}.
An extrinsic scatterer naturally explains the attenuation of the source's soft X-rays.
If the ionized fraction and the atomic fraction are comparable, photons in the range \(13.6\;{\rm eV} < E \lesssim 3\;{\rm keV}\) are absorbed by the scattering medium via photoionization before being transmitted or reflected.
For hard X-rays \(E \gtrsim 3\;{\rm keV}\), opacity is dominated by Thomson scattering --- so they should be observed both in a reflection geometry and in a low-moderate \(\tau\) backlit geometry.
Considering the bounds on X-ray luminosity in this range \citep{Sacchi2025}, the central source would have to be intrinsically X-ray weak \citep{PacucciNarayan2024, MadauHaardt2024, Lambrides2026, Sneppen2026_quenching}.

An optically thick intrinsic geometry completely obscures any internal X-ray emission:
Compton scattering reduces a photon's energy by \(\Delta E \sim \frac{E^2}{m_e c^2}\), so down-scattering to 3 keV (where photoionization dominates) takes \( n \sim \frac{m_e c^2}{3\,\text{keV}} \sim 10^2 \) scatterings, meaning all X-rays are absorbed for \( \tau \gtrsim \sqrt{n} \sim 10 \).

\begin{table*}
    \centering
    \begin{tblr}{
        colspec = { c c c c },
        row{1} = {font=\bfseries},
        column{1} = {font=\bfseries},
        hlines, vlines
    }
         & Backlit & Reflection & Deep Intrinsic \\
         Required \(\tau\) & \(1\lesssim\tau\lesssim3\) & \(\tau\gg1\) & \(\tau\gg\sqrt{\frac{\kps}{\kappa_\text{cont}}}\) \\
         Width scaling & \(w \sim \tau v_e\) & \(\text{FWHM} \approx 2 (1+\mu) v_e\) & \(\text{FWHM} \sim\text{few }v_e\) \\
         Wing profile & Exponential & Power-law (\(v^{-2}\)) & Power-law (\(v^{-1}\)), steeper in NLTE \\
         Multi-line profiles & Identical across lines & Identical across lines & Can vary \\
         Wing symmetry & Asymmetric for outflows & Outflow geometry dependent & Symmetric \\
         Polarization & Low & High & Low \\
         X-ray weakness & If source is weak & If source is weak & Always \\
    \end{tblr}
    \caption{Summary of physical requirements and observational signatures for the three electron-scattering line broadening geometries.}
    \label{tab:summary}
\end{table*}

\section{Summary}
\label{sec:summary}

We have examined three electron-scattering geometries for broad emission line formation in LRDs, summarized in \cref{tab:summary}.
Explaining LRDs' \(\Halpha\) line broadening with a backlit scatterer requires the Thomson optical depth \(\tau\) to fall within a narrow range of roughly \(1 \lesssim \tau \lesssim 3\) \citep[in agreement with][]{Sneppen2026_simulation}.
Without a physical mechanism to cap the electron column density, this requirement constitutes a significant fine-tuning problem, struggling to explain the absence of LRDs with exponential widths far exceeding \(1500\kms\).
Moreover, at these moderate optical depths, outflows induce a significant redward frequency drift during scattering, conflicting with the observed red-blue wing symmetry of LRD broad lines.

Optically thick (\(\tau \gg 1\)) reflection and deep intrinsic line formation avoid column-density fine-tuning, saturating at FWHMs of a few \(v_e\) across a wide range of column densities while yielding power-law rather than exponential wings (\(\sim v^{-2}\) for reflection, and a broken power-law for saturated intrinsic emission).
Deep intrinsic photospheres also naturally preserve wing symmetry in outflows.

Three observational diagnostics can distinguish between reflection and deep intrinsic line formation:
\begin{enumerate}
    \item \emph{Multi-line profiles:}
    Extrinsic scattering (backlit or reflection) predicts identical profiles across all hydrogen transitions, in tension with \(\Halpha\), \(\Hbeta\), and \(\Pabeta\) line width differences reported in LRDs \citep{Brazzini2025_antiThomson, Matthee2026}, whereas intrinsic formation permits transition-dependent spatial source functions.
    \item \emph{Spectro-polarimetry:}
    Reflection imprints viewing-angle-dependent linear polarization that flips from surface-perpendicular in the single-scattered core (\(x \lesssim 1\)) to surface-parallel in the multiply-scattered wings (\(x \gg 1\)), whereas nearly spherical intrinsic envelopes produce little net polarization.
    \item \emph{X-ray weakness:}
    Deep intrinsic envelopes completely attenuate internal X-rays via Compton down-scattering, whereas extrinsic geometries require an intrinsically X-ray-weak central engine \citep{Yue2024, Sacchi2025, Sneppen2026_quenching}.
    While the rare X-ray-detected LRDs are often interpreted as transitional ``late-stage'' objects \citep{Kocevski2025, Hviding2026, Li2026}, X-ray detections across a significant fraction of typical LRDs would decisively rule out deep intrinsic geometries.
\end{enumerate}


\begin{acknowledgments}
We thank Seok-Jun Chang for a useful discussion.
EM gratefully acknowledges support from the Milner Fellowship. 
This research was partially supported by an NSF/BSF grant and a GIF grant.
This work is based in part on observations made with the NASA/ESA/CSA James Webb Space Telescope.   Support for US investigators in Program \# JWST-AR-10935.002-A was provided by NASA through a grant from the Space Telescope Science Institute, which is operated by the Association of Universities for Research in Astronomy, Inc., under NASA contract NAS5-03127.
\end{acknowledgments}

\appendix

\section{The exponential width and the FWHM of backlit broadened lines}
\label{sec:backlit_width_and_FWHM}

\subsection{Planar geometry}

As shown in \citet{Modelevsky2026}, the transmitted flux through a plane of Thomson optical depth \(\tau_0 \gg 1\) has the spectral shape
\begin{equation}
    F \sim \frac{e^{-\frac{v}{w}}}{\left(1 + e^{-\frac{v}{w}}\right)^2} ~, \quad
    w = \sqrt\frac{3}{2} \frac{\tau_0 + \frac{2}{\sqrt3}}{\pi} v_e ~.
\end{equation}
The FWHM of this profile is
\begin{equation}
    \text{FWHM} = -2 \log\left(3-\sqrt8\right) w \approx
    \left( 590 \tau_0 + 680 \right) \kms \parfrac{T}{6000\;{\rm K}}^\half ~.
\end{equation}

\subsection{Spherical geometry}

Consider a homogeneous spherical shell of Thomson depth \( \tau_0 \gg 1 \) with inner and outer radii \(R_\text{in}\) and \(R_\text{out}\), with a source of photons at its center.
Defining the ratio \(\epsilon \equiv R_{\rm in}/R_{\rm out} < 1\), the optical depth \(\tau\) maps to radius as \(r(\tau) = R_\text{out} (1 - \epsilon) \frac{\tau}{\tau_0}\).
We denote the inner boundary \(\tau_1 = \frac{\epsilon}{1-\epsilon} \tau_0\) and the outer boundary \(\tau_2 = \frac{1}{1-\epsilon} \tau_0\).

In spherical symmetry, the diffusion equation for the spatial distribution of $n$-scattered photons \(j(n,\tau)\) is
\begin{equation}
    \pdv{j}{n} = \frac{1}{3\tau^2} \pdv{}{\tau} \left( \tau^2 \pdv{j}{\tau} \right) ~.
\end{equation}
Substituting \(u(n,\tau) \equiv \tau j(n,\tau)\) recovers the 1D Cartesian equation \( \pdv{u}{n} = \frac{1}{3} \pdv[2]{u}{\tau} \), which admits the separable eigenfunctions \( u_k(n,\tau) = A_k e^{-\alpha_k n} \sin(q_k \tau + \phi_k) \), with \( q_k \equiv \sqrt{3\alpha_k} \).

At the outer vacuum boundary \( \left. \pdv{j}{\tau} \right|_{\tau_2} = -\sqrt{3} j \), which translates to \( \left. \pdv{u}{\tau} \right|_{\tau_2} = - \left( \sqrt3 - \frac{1}{\tau_2} \right) u \).
This gives \( \tan(q_k \tau_2 + \phi_k) \approx -q_k/\sqrt{3} \) for \( \tau_2 \gg 1 \).
At the inner boundary, the empty central cavity perfectly conserves photons, imposing a zero net-flux condition: \( \left. \pdv{j}{\tau} \right|_{\tau_1} = 0  \implies \left. \pdv{u}{\tau} \right|_{\tau_1} = \frac{u}{\tau_1}\).
This gives \( \tan(q_k \tau_1 + \phi_k) = q_k \tau_1 \).

Combining these boundary conditions, we obtain:
\begin{equation}
    q_k \tau_0 + \frac{q_k}{\sqrt{3}} + \arctan(q_k \tau_1) = k\pi ~.
\end{equation}
Defining \( \xi_k \equiv q_k \left( \tau_0 + \frac{1}{\sqrt3} \right) \), the eigenvalues are determined by the transcendental equation:
\begin{equation}
\label{eq:xi_eig}
    \xi_k + \arctan \left( \frac{\epsilon}{1-\epsilon} \xi_k \right) = k\pi ~.
\end{equation}

To determine the line profile, we calculate the projection amplitudes $A_k$ from the unscattered spatial distribution at the inner boundary, \(u(0,\tau) \propto \delta(\tau - \tau_1)\).
Focusing strictly on the $k$-dependence:
\begin{equation}
    A_k \propto \int_{\tau_1}^{\tau_2} \delta(\tau-\tau_1) \sin(q_k \tau + \phi_k) \dd\tau = \sin \left( q_k \tau_1 + \phi_k \right) = \frac{q_k \tau_1}{\sqrt{1 + (q_k \tau_1)^2}} ~.
\end{equation}

The outgoing flux \( F_\text{out}(x) \) is obtained by summing the flux at the outer boundary over the number of scatterings \(n\).
Using \( \sin(q_k \tau_2 + \phi_k) \approx (-1)^{k-1} \frac{q_k}{\sqrt3} \) from the outer boundary condition:
\begin{equation}
\begin{split}
    F_\text{out}(x) &= \sum_{n=1}^\infty \frac{e^{-\frac{x^2}{2n}}}{\sqrt{2\pi n}} \frac{j(n,\tau_2)}{\sqrt3}
    \propto \sum_{k=1}^\infty \sum_{n=1}^\infty A_k \sin \left( q_k \tau_2 + \phi_k \right) n^{-\half}e^{-\frac{x^2}{2n}- \frac{q_k^2 n}{3}} \\
    &\propto \sum_{k=1}^\infty \frac{A_k \sin \left( q_k \tau_2 + \phi_k \right)}{q_k} e^{-\sqrt\frac{2}{3} q_k |x|} \\
    &\propto \sum_{k=1}^\infty (-1)^{k-1} \frac{\xi_k}{\sqrt{1 + \left( \frac{\epsilon}{1-\epsilon} \xi_k \right)^2}} \exp \left[ - \sqrt\frac{2}{3} \frac{|x|}{\tau_0 + \frac{1}{\sqrt3}} \xi_k \right] ~.
\end{split}
\end{equation}

The leading order gives the exponential width \(w = \sqrt\frac{3}{2} \frac{\tau_0 + \frac{1}{\sqrt3}}{\xi_1} v_e\).
To evaluate the FWHM, the sum must be estimated.
This can be done numerically for any \(\epsilon\) using \cref{eq:xi_eig}, or analytically in limiting cases.

\subsubsection{Full sphere}

For a full sphere, \(\epsilon=0\) and \cref{eq:xi_eig} gives \(\xi_k = k \pi\).
\begin{equation}
    F_\text{out} \propto \sum_{k=1}^\infty (-1)^{k-1} k \exp \left[ - \sqrt\frac{2}{3} \frac{\pi |x|}{\tau_0 + \frac{1}{\sqrt3}} k \right]
    = \frac{e^{-\frac{v}{w}}}{\left( 1 + e^{-\frac{v}{w}} \right)^2} = \frac{1}{4 \cosh^2 \parfrac{v}{2w}} ~,
\end{equation}
where
\begin{equation}
    w = \sqrt\frac{3}{2} \frac{\tau_0 + \frac{1}{\sqrt3}}{\pi} v_e
    \quad \text{and} \quad 
    \text{FWHM} = -2 \log\left(3-\sqrt8\right) w \approx 3.53 w ~.
\end{equation}

\subsubsection{Thin shell}

For a thin shell, \(\epsilon \to 1\) and \cref{eq:xi_eig} gives \(\xi_k = \left( k - \half \right) \pi \).
\begin{equation}
    F_\text{out} \propto \sum_{k=1}^\infty (-1)^{k-1} \exp \left[ - \sqrt\frac{2}{3} \frac{\pi |x|}{\tau_0 + \frac{1}{\sqrt3}} \left(k - \half\right) \right]
    = \frac{e^{-\frac{v}{w}}}{1 + e^{-2\frac{v}{w}}} = \frac{1}{2\cosh\parfrac{v}{w}} ~,
\end{equation}
where
\begin{equation}
    w = \sqrt\frac{3}{2} \frac{2\tau_0 + \frac{2}{\sqrt3}}{\pi} v_e
    \quad \text{and} \quad 
    \text{FWHM} = 2 \cosh^{-1} (2) w \approx 2.63 w ~.
\end{equation}
Note that this is the same exponential width as in the planar case, with \(2\tau_0\) serving as the total optical depth.
This is because in a thin shell, reflected photons hit the other side;
so the system can be thought of as two slabs around the source.
The only difference between the thin shell and the slab cases is where the photons are injected, and this is what makes the functional shape (and the FWHM) different.

\section{Intrinsic line shape for a uniform source and no line absorption}
\label{sec:int_uniform}

Without line re-absorption, the line flux of a semi-infinite medium with a uniform source in \(\tau\) diverges logarithmically, so a finite optical depth \(\tau_0\) must be considered.
Following \citet{Modelevsky2026} with a uniform initial distribution instead of a \(\delta\)-function, in the \(\tau_0 \gg 1\) limit, the eigenvalues and eigenfunctions for a decomposition of the form \(j(n,\tau) = \sum_k A_k e^{-\alpha_k n} u_k(\tau)\) are
\begin{equation}
    \alpha_k \approx \frac{\pi^2}{3} \parfrac{k}{\tau_0 + 2/\sqrt3}^2 ~,\quad
    u_k(\tau) \approx \sin \left( \sqrt{3\alpha_k} \tau + \sqrt{\alpha_k} \right) ~.
\end{equation}
The amplitudes scale as
\begin{equation}
    A_k \propto \int_0^{\tau_0} \sin \left( \sqrt{3\alpha_k} \tau + \sqrt{\alpha_k} \right) \dd{\tau} = \frac{\cos \sqrt{\alpha_k} - \cos (k\pi - \sqrt{\alpha_k})}{\sqrt{3\alpha_k}} = \frac{\cos\sqrt{\alpha_k}}{\sqrt{3\alpha_k}} \left[ 1 - (-1)^k \right]
    ~.
\end{equation}
The outgoing flux is then
\begin{equation}
\label{eq:int_flat_source_Fout}
\begin{split}
    F_\text{out}(x) &\propto
    \sum_{k=1}^\infty A_k (-1)^{k-1} e^{-\sqrt{2\alpha_k}|x|}
    \propto \sum_{m=0}^\infty \frac{e^{-\gamma |x| (2m+1)}}{2m + 1} \\
    F_\text{out}(x) &\propto \log \parfrac{1 + e^{-\gamma|x|}}{1 - e^{-\gamma |x|}} ~,
    \quad\text{where}\quad 
    \gamma = \sqrt\frac{2}{3} \frac{\pi}{\tau_0 + 2/\sqrt3} ~.
\end{split}
\end{equation}

This function diverges for \(x\to0\) due to the unphysical diffusion treatment of \(n<1\) scattering states.
Stated another way, diffusion only holds for eigenmodes with wavelengths longer than the Thomson mean free path, so the \(k\)-sum in equation~\eqref{eq:int_flat_source_Fout} should be truncated at \(k_\text{max} \sim \tau_0\).
Therefore, the core saturates at roughly \(\log\tau_0\) for \(|x| \lesssim 1\).

\begin{figure}
    \centering
    \includegraphics[width=0.75\linewidth]{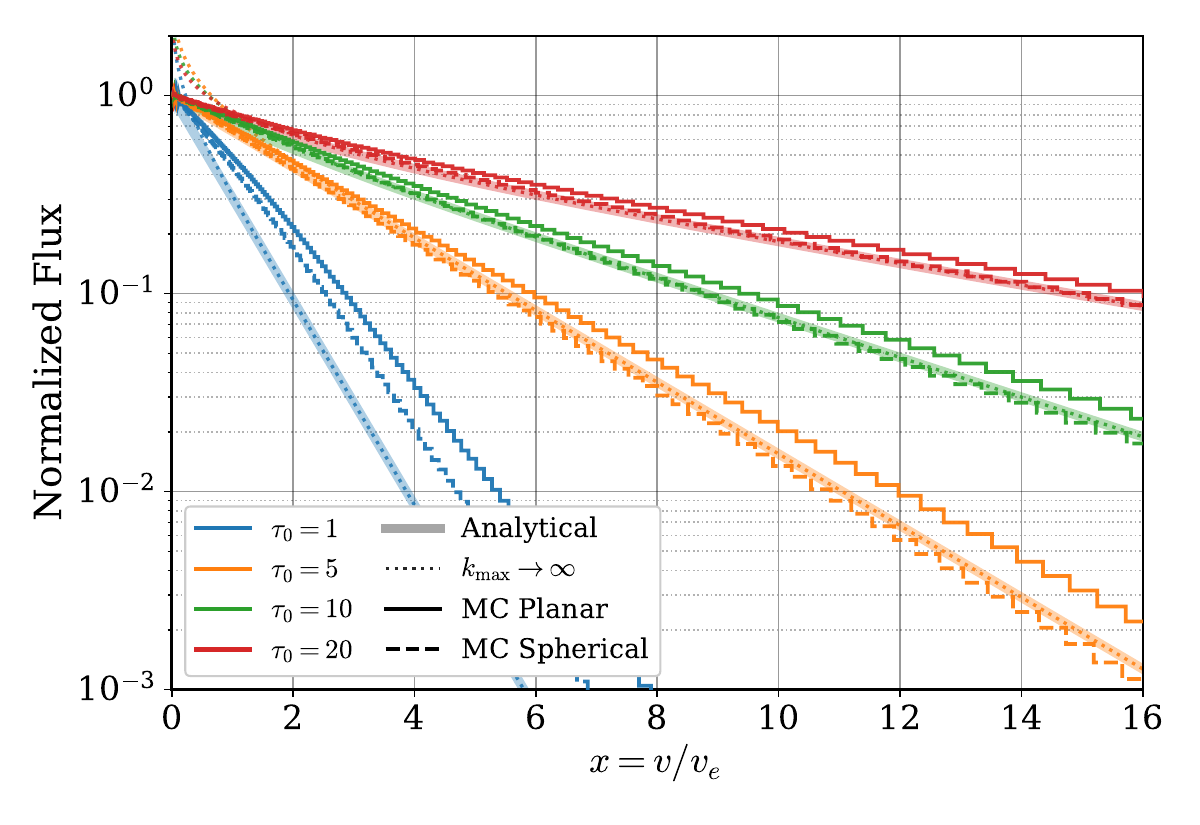}
    \caption{
        Broad line profiles for an unsaturated intrinsic source uniform in Thomson optical depth \(\tau\), shown for several total optical depths \(\tau_0\).
        The wide semi-transparent curves show the analytical diffusion approximation from equation~\eqref{eq:int_flat_source_Fout} truncated at \(k_\text{max} = \left\lfloor \frac{1}{\gamma} \right\rfloor\), while the dotted curves show the untruncated sums (\(k_\text{max} \to \infty\)).
        For comparison, the stepped histograms show Monte Carlo results (scattered photons, \(n \ge 1\)) for a planar slab with two open boundaries (solid) and a spherical \(n_e \propto r^{-2}\) envelope with a \(\propto n_e^2\) source and an empty central cavity of radius ratio \(R_\text{in}/R_\text{out} = 10^{-3}\) (dashed).
        All profiles are normalized to equal \(1\) at \(x = 0\) (using the truncated analytical values and the \(|x| \le 0.1\) average for the simulations).
    }
    \label{fig:int_uniform_plot}
\end{figure}

\Cref{fig:int_uniform_plot} shows the resulting line profiles and compares them to Monte Carlo simulation results, both for a uniform source slab and for spherical geometry with \(n_e \sim r^{-2}\) and source \(\propto n_e^2\).
The agreement is better for higher optical depth, with \(\tau_0=1\) showing only qualitative similarity.
The results are consistent with the numerically calculated broad lines in Figure 3 of \citet{HuangChevalier2018}, where \(x=1\) is \(v=780\kms\) (for \(T=2\cdot10^4\;\text{K}\)).

\section{Asymmetric line shape in an outflowing backlit scatterer}
\label{sec:outflow_example}

To illustrate the outflow wing symmetry condition in equation~\eqref{eq:symmetric_wings_cond}, consider a spherical shell scatterer with a radial thickness \(\Delta R\) and outer radius \(R\) around an emitting and absorbing central region\footnote{If the central region were a cavity, then the average distance between consecutive scatterings would be much greater than the Thomson mean free path.}, and a uniform outflow speed \(v_\text{out}\).

The average lab-frame shift per scattering is
\begin{equation}
    v_\text{d} = - \left\langle \left( \vec{v}_2 - \vec{v}_1 \right) \cdot \hat{n} \right\rangle ~,
\end{equation}
where \(\vec{v}_1\) is the bulk velocity at the point of emission (or previous scattering), \(\vec{v}_2\) is the bulk velocity at the point of the scattering, and \(\hat{n}\) is the direction of the photon's path between the two points.
Assuming isotropic scattering and uniform Thomson opacity, it can be shown that
\begin{equation}
\label{eq:vd_full_formula}
    \frac{v_\text{d}}{v_\text{out}} = -\frac{2 \ell_\text{T}}{3 r} - \third e^{-r/\ell_\text{T}} \left( 1 - \frac{r}{\ell_\text{T}} - \frac{2\ell_\text{T}}{r} \right) - \third\parfrac{r}{\ell_\text{T}}^2 E_1\parfrac{r}{\ell_\text{T}} = -\frac{2 \ell_\text{T}}{3 r} + \mathcal{O}\left( e^{-r/\ell_\text{T}} \right) ~,
\end{equation}
where \(r\) is the emission radius, \(\ell_\text{T}\) is the Thomson mean free path, and \(E_1\) is the exponential integral function.
Assuming that \(\Delta R \ll R\) and \(\ell_\text{T} \ll R\) we get the simple approximation
\begin{equation}
    v_\text{d} \approx -\frac{2 \ell_\text{T}}{3 R} v_\text{out} = -\frac{2 \Delta R}{3 R \tau} v_\text{out} ~,
\end{equation}
where we have used \(\Delta R = \tau \ell_\text{T}\).

The line shape can be calculated as a sum over the number of scatterings before escape
\begin{equation}
\label{eq:outflow_exp_slopes}
    \sum_{n=1}^\infty e^{-\alpha n} \frac{e^{-\frac{\left(x-n x_\text{d}\right)^2}{2 n}}}{\sqrt{2\pi n}}
    \sim e^{-\sqrt{2 \alpha + x_\text{d}^2}|x| + x_\text{d} x}
    = e^{-\left(\sqrt{2 \alpha + x_\text{d}^2} \pm x_\text{d} \right) |x|} ~,
\end{equation}
where \(x = v / v_e\) is the dimensionless frequency shift, \(x_\text{d} = v_\text{d} / v_e\), and \(e^{-\alpha n}\) is the probability of staying in the scatterer for \(n\) scatterings.
This is an asymmetric exponential line profile, with exponential slopes \(\sqrt{2\alpha + x_\text{d}^2} \pm x_\text{d}\).
The parameter \(\alpha\) scales as \(\tau^{-2}\) for \(\tau \gg 1\) and as \(-\log\tau\) for \(\tau \ll 1\) \citep{Modelevsky2026}.
For the spherical shell geometry with an absorbing inner boundary, the diffusion problem has two open boundaries (as in Appendix~\ref{sec:int_uniform}), giving the \(\tau \gg 1\) asymptotic \( \alpha = \frac{\pi^2}{3 \left( \tau + \frac{2}{\sqrt3} \right)^2} \).

\begin{figure}
    \centering
    \includegraphics[width=0.75\linewidth]{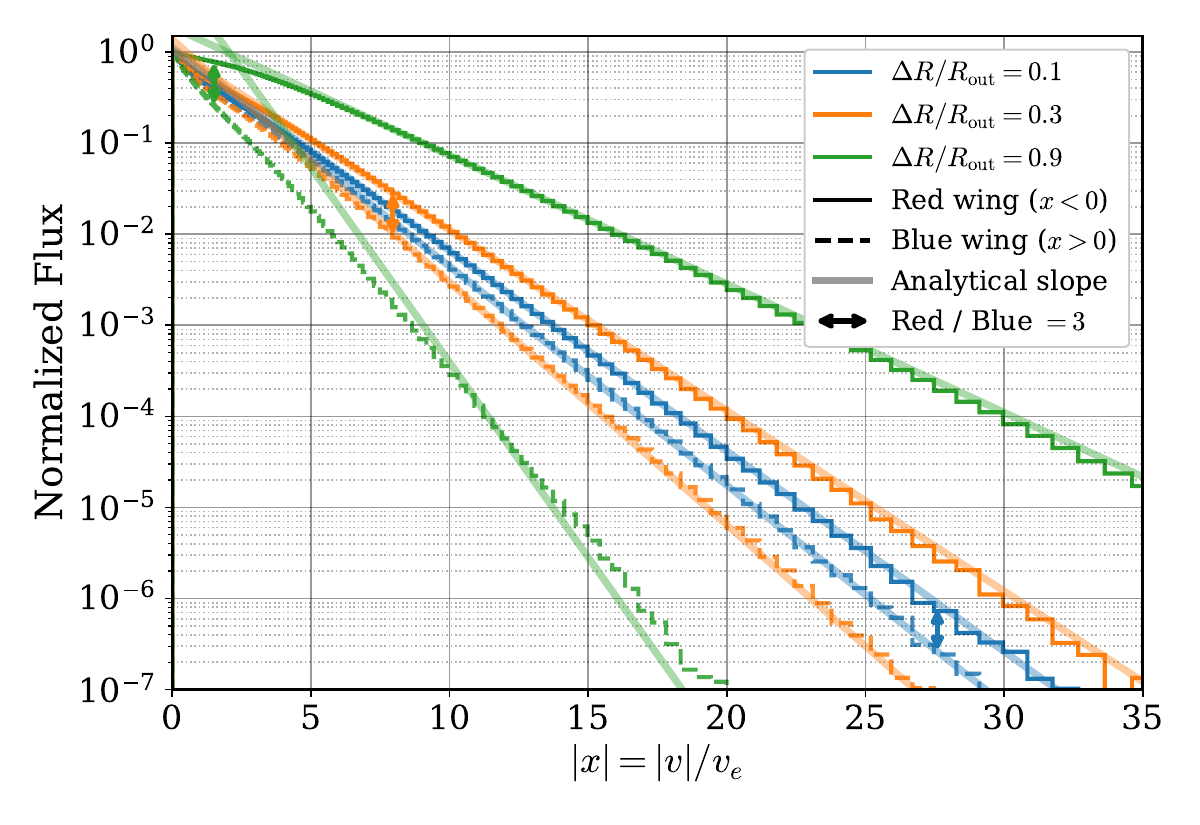}
    \caption{
        Red and blue line wings (normalized to 1 at \(x=0\)) for backlit spherical shells with \(v_e = v_\text{out}\), \(\tau = 3\), and \((R_\text{out} - R_\text{in}) / R_\text{out} = 0.1,0.3,0.9\).
        Analytical slopes follow equation~\eqref{eq:outflow_exp_slopes};
        for \(x_\text{d}\), equation~\eqref{eq:vd_full_formula} is used with \(r = (R_\text{in} + R_\text{out})/2\),
        and \(\alpha\) is derived from exponential fits to static simulations (for improved precision over the analytical formula).
        The normalization of the analytical slope lines is chosen for the best fit to the simulation in the range \(8<x<16\).
        Double arrows mark where the red/blue wing ratio reaches 3.
    }
    \label{fig:outflow_wings}
\end{figure}

\Cref{fig:outflow_wings} shows the asymmetric line wings from Monte Carlo simulations with \(v_\text{out} = v_e\), \(\tau=3\) and \(\Delta R / R = 0.1,0.3,0.9\).
Using equation~\eqref{eq:outflow_exp_slopes} with the analytical estimate for \(x_\text{d}\) from equation~\eqref{eq:vd_full_formula} provides well-fitting exponential slopes.
It can be seen that equation~\eqref{eq:symmetric_wings_cond} predicts the point of departure between the red/blue wings (where \(\text{red}/\text{blue}=3\)) correctly, \(x \sim \frac{\tau R}{\Delta R}\frac{v_e}{v_\text{out}}\).
From equation~\eqref{eq:outflow_exp_slopes}, the red-to-blue wing ratio is \(e^{2|x_\text{d}||x|}\), so it reaches \(3\) at \(|x| = \frac{\log 3}{2|x_\text{d}|} \approx \frac{3 \log 3}{4}\,\frac{\tau R}{\Delta R}\frac{v_e}{v_\text{out}} \approx 0.82\,\frac{\tau R}{\Delta R}\frac{v_e}{v_\text{out}}\).

\bibliography{references}{}

@article{Rusakov2026,
  title = {Little red dots as young supermassive black holes in dense ionized cocoons},
  volume = {649},
  ISSN = {1476-4687},
  url = {http://dx.doi.org/10.1038/s41586-025-09900-4},
  DOI = {10.1038/s41586-025-09900-4},
  number = {8097},
  journal = {Nature},
  publisher = {Springer Science and Business Media LLC},
  author = {Rusakov,  V. and Watson,  D. and Nikopoulos,  G. P. and Brammer,  G. and Gottumukkala,  R. and Harvey,  T. and Heintz,  K. E. and Damgaard,  R. and Sim,  S. A. and Sneppen,  A. and Vijayan,  A. P. and Adams,  N. and Austin,  D. and Conselice,  C. J. and Goolsby,  C. M. and Toft,  S. and Witstok,  J.},
  year = {2026},
  month = jan,
  pages = {574–579}
}

@ARTICLE{HuangChevalier2018,
       author = {{Huang}, Chenliang and {Chevalier}, Roger A.},
        title = "{Electron scattering wings on lines in interacting supernovae}",
      journal = {\mnras},
         year = 2018,
        month = mar,
       volume = {475},
       number = {1},
        pages = {1261-1273},
          doi = {10.1093/mnras/stx3163},
archivePrefix = {arXiv},
       eprint = {1712.01237},
 primaryClass = {astro-ph.HE},
       adsurl = {https://ui.adsabs.harvard.edu/abs/2018MNRAS.475.1261H}
}

@ARTICLE{Laor2006,
       author = {{Laor}, Ari},
        title = "{Evidence for Line Broadening by Electron Scattering in the Broad-Line Region of NGC 4395}",
      journal = {\apj},
         year = 2006,
        month = may,
       volume = {643},
       number = {1},
        pages = {112-119},
          doi = {10.1086/502798},
archivePrefix = {arXiv},
       eprint = {astro-ph/0601688},
 primaryClass = {astro-ph},
       adsurl = {https://ui.adsabs.harvard.edu/abs/2006ApJ...643..112L}
}

@ARTICLE{Chang2026,
       author = {{Chang}, Seok-Jun and {Gronke}, Max and {Matthee}, Jorryt and {Mason}, Charlotte},
        title = "{Impact of resonance, Raman, and Thomson scattering on hydrogen line formation in Little Red Dots}",
      journal = {\mnras},
         year = 2026,
        month = feb,
       volume = {545},
       number = {4},
          eid = {staf2131},
        pages = {staf2131},
          doi = {10.1093/mnras/staf2131},
archivePrefix = {arXiv},
       eprint = {2508.08768},
 primaryClass = {astro-ph.GA},
       adsurl = {https://ui.adsabs.harvard.edu/abs/2026MNRAS.545f2131C}
}

@ARTICLE{Kido2025,
       author = {{Kido}, Daisaburo and {Ioka}, Kunihito and {Hotokezaka}, Kenta and {Inayoshi}, Kohei and {Irwin}, Christopher M.},
        title = "{Black hole envelopes in Little Red Dots}",
      journal = {\mnras},
         year = 2025,
        month = dec,
       volume = {544},
       number = {4},
        pages = {3407-3416},
          doi = {10.1093/mnras/staf1898},
archivePrefix = {arXiv},
       eprint = {2505.06965},
 primaryClass = {astro-ph.HE},
       adsurl = {https://ui.adsabs.harvard.edu/abs/2025MNRAS.544.3407K}
}

@ARTICLE{Begelman2026,
       author = {{Begelman}, Mitchell C. and {Dexter}, Jason},
        title = "{Little Red Dots as Late-stage Quasi-stars}",
      journal = {\apj},
         year = 2026,
        month = jan,
       volume = {996},
       number = {1},
          eid = {48},
        pages = {48},
          doi = {10.3847/1538-4357/ae274a},
archivePrefix = {arXiv},
       eprint = {2507.09085},
 primaryClass = {astro-ph.GA},
       adsurl = {https://ui.adsabs.harvard.edu/abs/2026ApJ...996...48B}
}

@ARTICLE{Sneppen2026_quenching,
       author = {{Sneppen}, Albert and {Watson}, Darach and {Matthews}, James H. and {Sim}, Stuart A.},
        title = "{Quenching of X-ray emission in little red dots by both Compton-thick gas and high accretion rates}",
      journal = {\aap},
         year = 2026,
        month = aug,
       volume = {712},
          eid = {A61},
        pages = {A61},
          doi = {10.1051/0004-6361/202660947},
archivePrefix = {arXiv},
       eprint = {2605.15263},
 primaryClass = {astro-ph.GA},
       adsurl = {https://ui.adsabs.harvard.edu/abs/2026A&A...712A..61S}
}

@ARTICLE{Furtak2023,
       author = {{Furtak}, Lukas J. and {Zitrin}, Adi and {Plat}, Ad{\`e}le and {Fujimoto}, Seiji and {Wang}, Bingjie and {Nelson}, Erica J. and {Labb{\'e}}, Ivo and {Bezanson}, Rachel and {Brammer}, Gabriel B. and {van Dokkum}, Pieter and {Endsley}, Ryan and {Glazebrook}, Karl and {Greene}, Jenny E. and {Leja}, Joel and {Price}, Sedona H. and {Smit}, Renske and {Stark}, Daniel P. and {Weaver}, John R. and {Whitaker}, Katherine E. and {Atek}, Hakim and {Chevallard}, Jacopo and {Curtis-Lake}, Emma and {Dayal}, Pratika and {Feltre}, Anna and {Franx}, Marijn and {Fudamoto}, Yoshinobu and {Marchesini}, Danilo and {Mowla}, Lamiya A. and {Pan}, Richard and {Suess}, Katherine A. and {Vidal-Garc{\'\i}a}, Alba and {Williams}, Christina C.},
        title = "{JWST UNCOVER: Extremely Red and Compact Object at z $_{phot}$ ≃ 7.6 Triply Imaged by A2744}",
      journal = {\apj},
         year = 2023,
        month = aug,
       volume = {952},
       number = {2},
          eid = {142},
        pages = {142},
          doi = {10.3847/1538-4357/acdc9d},
archivePrefix = {arXiv},
       eprint = {2212.10531},
 primaryClass = {astro-ph.GA},
       adsurl = {https://ui.adsabs.harvard.edu/abs/2023ApJ...952..142F}
}

@ARTICLE{Matthee2024,
       author = {{Matthee}, Jorryt and {Naidu}, Rohan P. and {Brammer}, Gabriel and {Chisholm}, John and {Eilers}, Anna-Christina and {Goulding}, Andy and {Greene}, Jenny and {Kashino}, Daichi and {Labbe}, Ivo and {Lilly}, Simon J. and {Mackenzie}, Ruari and {Oesch}, Pascal A. and {Weibel}, Andrea and {Wuyts}, Stijn and {Xiao}, Mengyuan and {Bordoloi}, Rongmon and {Bouwens}, Rychard and {van Dokkum}, Pieter and {Illingworth}, Garth and {Kramarenko}, Ivan and {Maseda}, Michael V. and {Mason}, Charlotte and {Meyer}, Romain A. and {Nelson}, Erica J. and {Reddy}, Naveen A. and {Shivaei}, Irene and {Simcoe}, Robert A. and {Yue}, Minghao},
        title = "{Little Red Dots: An Abundant Population of Faint Active Galactic Nuclei at z {\ensuremath{\sim}} 5 Revealed by the EIGER and FRESCO JWST Surveys}",
      journal = {\apj},
         year = 2024,
        month = mar,
       volume = {963},
       number = {2},
          eid = {129},
        pages = {129},
          doi = {10.3847/1538-4357/ad2345},
archivePrefix = {arXiv},
       eprint = {2306.05448},
 primaryClass = {astro-ph.GA},
       adsurl = {https://ui.adsabs.harvard.edu/abs/2024ApJ...963..129M}
}

@article{Setton2025,
  title = {Little Red Dots at an Inflection Point: Ubiquitous V-shaped Turnover Consistently Occurs at the Balmer Limit},
  volume = {995},
  ISSN = {1538-4357},
  url = {http://dx.doi.org/10.3847/1538-4357/ae1500},
  DOI = {10.3847/1538-4357/ae1500},
  number = {1},
  journal = {\apj},
  publisher = {American Astronomical Society},
  author = {Setton,  David J. and Greene,  Jenny E. and de Graaff,  Anna and Ma 马,  Yilun 逸伦 and Leja,  Joel and Matthee,  Jorryt and Bezanson,  Rachel and Boogaard,  Leindert A. and Cleri,  Nikko J. and Katz,  Harley and Labbe,  Ivo and Maseda,  Michael V. and McConachie,  Ian and Miller,  Tim B. and Price,  Sedona H. and Suess,  Katherine A. and van Dokkum,  Pieter and Wang 王,  Bingjie 冰洁 and Weibel,  Andrea and Whitaker,  Katherine E. and Williams,  Christina C.},
  year = {2025},
  month = Dec,
  pages = {118}
}

@ARTICLE{deGraaff2025census,
       author = {{de Graaff}, Anna and {Brammer}, Gabriel and {Weibel}, Andrea and {Lewis}, Zach and {Maseda}, Michael V. and {Oesch}, Pascal A. and {Bezanson}, Rachel and {Boogaard}, Leindert A. and {Cleri}, Nikko J. and {Cooper}, Olivia R. and {Gottumukkala}, Rashmi and {Greene}, Jenny E. and {Hirschmann}, Michaela and {Hviding}, Raphael E. and {Katz}, Harley and {Labb{\'e}}, Ivo and {Leja}, Joel and {Matthee}, Jorryt and {McConachie}, Ian and {Miller}, Tim B. and {Naidu}, Rohan P. and {Price}, Sedona H. and {Rix}, Hans-Walter and {Setton}, David J. and {Suess}, Katherine A. and {Wang}, Bingjie and {Whitaker}, Katherine E. and {Williams}, Christina C.},
        title = "{RUBIES: A complete census of the bright and red distant Universe with JWST/NIRSpec}",
      journal = {\aap},
         year = 2025,
        month = may,
       volume = {697},
          eid = {A189},
        pages = {A189},
          doi = {10.1051/0004-6361/202452186},
archivePrefix = {arXiv},
       eprint = {2409.05948},
 primaryClass = {astro-ph.GA},
       adsurl = {https://ui.adsabs.harvard.edu/abs/2025A&A...697A.189D}
}

@ARTICLE{Scholtz2026,
       author = {{Scholtz}, J. and {D'Eugenio}, F. and {Maiolino}, R. and {Brazzini}, M. and {{\"U}bler}, H. and {Ji}, X. and {Perna}, M. and {Sun}, F. and {Brocchi}, G. and {Carniani}, S. and {Cresci}, G. and {Ivey}, L.~R. and {Juod{\v{z}}balis}, I. and {Marconi}, A. and {Mazzolari}, G. and {Risaliti}, G. and {Trefoloni}, B.},
        title = "{Little Red and Blue Dots: simply stratified Broad Line Regions}",
      journal = {arXiv e-prints},
         year = 2026,
        month = mar,
          eid = {arXiv:2603.22277},
        pages = {arXiv:2603.22277},
          doi = {10.48550/arXiv.2603.22277},
archivePrefix = {arXiv},
       eprint = {2603.22277},
 primaryClass = {astro-ph.GA},
       adsurl = {https://ui.adsabs.harvard.edu/abs/2026arXiv260322277S}
}

@ARTICLE{RothKasen2018,
       author = {{Roth}, Nathaniel and {Kasen}, Daniel},
        title = "{What Sets the Line Profiles in Tidal Disruption Events?}",
      journal = {\apj},
         year = 2018,
        month = mar,
       volume = {855},
       number = {1},
          eid = {54},
        pages = {54},
          doi = {10.3847/1538-4357/aaaec6},
archivePrefix = {arXiv},
       eprint = {1707.02993},
 primaryClass = {astro-ph.HE},
       adsurl = {https://ui.adsabs.harvard.edu/abs/2018ApJ...855...54R}
}

@ARTICLE{Chugai2001,
       author = {{Chugai}, N.~N.},
        title = "{Broad emission lines from the opaque electron-scattering environment of SN 1998S}",
      journal = {\mnras},
         year = 2001,
        month = oct,
       volume = {326},
       number = {4},
        pages = {1448-1454},
          doi = {10.1111/j.1365-2966.2001.04717.x},
archivePrefix = {arXiv},
       eprint = {astro-ph/0106234},
 primaryClass = {astro-ph},
       adsurl = {https://ui.adsabs.harvard.edu/abs/2001MNRAS.326.1448C}
}

@ARTICLE{JuodzbalisAbsorption2026,
       author = {{Juod{\v{z}}balis}, Ignas and {Ji}, Xihan and {D'Eugenio}, Francesco and {Scholtz}, Jan and {Maiolino}, Roberto and {Stoffers}, Amanda and {Marconi}, Alessandro and {Bertola}, Elena and {Bunker}, Andrew J. and {Carniani}, Stefano and {Cresci}, Giovanni and {Curtis-Lake}, Emma and {Ma}, Zheng and {Marconcini}, Cosimo and {Parlanti}, Eleonora and {Rinaldi}, Pierluigi and {Robertson}, Brant and {{\"U}bler}, Hannah and {Venturi}, Giacomo and {Zhang}, Junyu},
        title = "{An (in)complete NIRSpec census of Balmer absorption in Type 1 AGN -- radiation-driven outflows in little red dots, quasars and variable stars}",
      journal = {arXiv e-prints},
         year = 2026,
        month = jul,
          eid = {arXiv:2607.19057},
        pages = {arXiv:2607.19057},
          doi = {10.48550/arXiv.2607.19057},
archivePrefix = {arXiv},
       eprint = {2607.19057},
 primaryClass = {astro-ph.GA},
       adsurl = {https://ui.adsabs.harvard.edu/abs/2026arXiv260719057J}
}

@ARTICLE{Sneppen2026_simulation,
       author = {{Sneppen}, A. and {Watson}, D. and {Matthews}, J.~H. and {Nikopoulos}, G. and {Allen}, N. and {Brammer}, G. and {Damgaard}, R. and {Heintz}, K.~E. and {Knigge}, C. and {Long}, K.~S. and {Rusakov}, V. and {Sim}, S.~A. and {Witstok}, J.},
        title = "{Inside the cocoon: a comprehensive explanation of the spectra of Little Red Dots}",
      journal = {arXiv e-prints},
         year = 2026,
        month = jan,
          eid = {arXiv:2601.18864},
        pages = {arXiv:2601.18864},
          doi = {10.48550/arXiv.2601.18864},
archivePrefix = {arXiv},
       eprint = {2601.18864},
 primaryClass = {astro-ph.GA},
       adsurl = {https://ui.adsabs.harvard.edu/abs/2026arXiv260118864S}
}

@ARTICLE{Modelevsky2026,
       author = {{Modelevsky}, Elisha and {Nitzan}, Omri and {Sari}, Re'em and {Quataert}, Eliot},
        title = "{Emission line formation in scattering dominated media: implications for LRDs}",
      journal = {arXiv e-prints},
         year = 2026,
        month = aug,
          eid = {arXiv:2608.05283},
        pages = {arXiv:2608.05283},
          doi = {10.48550/arXiv.2608.05283},
archivePrefix = {arXiv},
       eprint = {2608.05283},
 primaryClass = {astro-ph.GA},
       adsurl = {https://ui.adsabs.harvard.edu/abs/2026arXiv260805283M}
}

@ARTICLE{LightmanRybicki1980_reflection,
       author = {{Lightman}, A.~P. and {Rybicki}, G.~B.},
        title = "{Inverse Compton reflection - The steady-state theory}",
      journal = {\apj},
         year = 1980,
        month = mar,
       volume = {236},
        pages = {928-944},
          doi = {10.1086/157820},
       adsurl = {https://ui.adsabs.harvard.edu/abs/1980ApJ...236..928L}
}

@ARTICLE{Sacchi2025,
       author = {{Sacchi}, Andrea and {Bogd{\'a}n}, {\'A}kos},
        title = "{Chandra Rules Out Super-Eddington Accretion Models for Little Red Dots}",
      journal = {\apjl},
         year = 2025,
        month = aug,
       volume = {989},
       number = {2},
          eid = {L30},
        pages = {L30},
          doi = {10.3847/2041-8213/adf5c8},
archivePrefix = {arXiv},
       eprint = {2505.09669},
 primaryClass = {astro-ph.GA},
       adsurl = {https://ui.adsabs.harvard.edu/abs/2025ApJ...989L..30S}
}

@BOOK{Chandrasekhar1960,
       author = {{Chandrasekhar}, Subrahmanyan},
        title = "{Radiative transfer}",
         year = 1960,
    publisher = {Dover Publications},
       adsurl = {https://ui.adsabs.harvard.edu/abs/1960ratr.book.....C}
}

@ARTICLE{SunyaevTitarchuk1985,
       author = {{Sunyaev}, R.~A. and {Titarchuk}, L.~G.},
        title = "{Comptonization of low-frequency radiation in accretion disks Angular distribution and polarization of hard radiation}",
      journal = {\aap},
         year = 1985,
        month = feb,
       volume = {143},
       number = {2},
        pages = {374-388},
       adsurl = {https://ui.adsabs.harvard.edu/abs/1985A&A...143..374S}
}

@ARTICLE{Hviding2025,
       author = {{Hviding}, Raphael E. and {de Graaff}, Anna and {Miller}, Tim B. and {Setton}, David J. and {Greene}, Jenny E. and {Labb{\'e}}, Ivo and {Brammer}, Gabriel and {Bezanson}, Rachel and {Boogaard}, Leindert A. and {Cleri}, Nikko J. and {Leja}, Joel and {Maseda}, Michael V. and {McConachie}, Ian and {Matthee}, Jorryt and {Naidu}, Rohan P. and {Oesch}, Pascal A. and {Wang}, Bingjie and {Whitaker}, Katherine E. and {Williams}, Christina C.},
        title = "{RUBIES: A spectroscopic census of little red dots: All point sources with v-shaped continua have broad lines}",
      journal = {\aap},
         year = 2025,
        month = oct,
       volume = {702},
          eid = {A57},
        pages = {A57},
          doi = {10.1051/0004-6361/202555816},
archivePrefix = {arXiv},
       eprint = {2506.05459},
 primaryClass = {astro-ph.GA},
       adsurl = {https://ui.adsabs.harvard.edu/abs/2025A&A...702A..57H}
}

@ARTICLE{Sneppen2026_LBD,
       author = {{Sneppen}, Albert and {Watson}, Darach and {Matthews}, James H. and {Nikopoulos}, Georgios},
        title = "{The nature of `little blue dots'}",
      journal = {\aap},
         year = 2026,
        month = oct,
       volume = {714},
          eid = {A465},
        pages = {A465},
          doi = {10.1051/0004-6361/202661427},
archivePrefix = {arXiv},
       eprint = {2606.12509},
 primaryClass = {astro-ph.GA},
       adsurl = {https://ui.adsabs.harvard.edu/abs/2026A&A...714A.465S}
}

@ARTICLE{Risaliti1999,
       author = {{Risaliti}, G. and {Maiolino}, R. and {Salvati}, M.},
        title = "{The Distribution of Absorbing Column Densities among Seyfert 2 Galaxies}",
      journal = {\apj},
         year = 1999,
        month = sep,
       volume = {522},
       number = {1},
        pages = {157-164},
          doi = {10.1086/307623},
archivePrefix = {arXiv},
       eprint = {astro-ph/9902377},
 primaryClass = {astro-ph},
       adsurl = {https://ui.adsabs.harvard.edu/abs/1999ApJ...522..157R}
}

@ARTICLE{Kokorev2026,
       author = {{Kokorev}, Vasily and {Chisholm}, John and {Naidu}, Rohan P. and {Fujimoto}, Seiji and {Atek}, Hakim and {Brammer}, Gabriel and {Finkelstein}, Steven L. and {Akins}, Hollis B. and {Berg}, Danielle A. and {Furtak}, Lukas J. and {Fei}, Qinyue and {Hsiao}, Tiger Yu-Yang and {Labb{\'e}}, Ivo and {Matthee}, Jorryt and {Mu{\~n}oz}, Julian B. and {Oesch}, Pascal A. and {Pan}, Richard and {Rinaldi}, Pierluigi and {Saldana-Lopez}, Alberto and {Schaerer}, Daniel and {Volonteri}, Marta and {Zitrin}, Adi},
        title = "{The Deepest GLIMPSE of a Dense Gas Cocoon Enshrouding a Little Red Dot}",
      journal = {\apj},
         year = 2026,
        month = jun,
       volume = {1004},
       number = {2},
          eid = {153},
        pages = {153},
          doi = {10.3847/1538-4357/ae4ed7},
archivePrefix = {arXiv},
       eprint = {2511.07515},
 primaryClass = {astro-ph.GA},
       adsurl = {https://ui.adsabs.harvard.edu/abs/2026ApJ..1004..153K}
}

@ARTICLE{Matthee2026,
       author = {{Matthee}, Jorryt and {Torralba}, Alberto and {Pezzulli}, Gabriele and {Naidu}, Rohan P. and {Chisholm}, John and {Mascia}, Sara and {Greene}, Jenny E. and {Ishikawa}, Yuzo and {Gronke}, Max and {Wuyts}, Stijn and {Bordoloi}, Rongmon and {Brammer}, Gabriel and {Chang}, Seok-Jun and {Eilers}, Anna-Christina and {de Graaff}, Anna and {Hviding}, Raphael E. and {Iani}, Edoardo and {Illingworth}, Garth and {Kashino}, Daichi and {Labbe}, Ivo and {Ma}, Yilun and {Maseda}, Michael V. and {Meyer}, Romain and {Nelson}, Erica and {Oesch}, Pascal and {Xiao}, Mengyuan},
        title = "{The Engine and its Flows: Little Red Dot spectra are shaped by the column densities of their gas envelopes}",
      journal = {arXiv e-prints},
         year = 2026,
        month = mar,
          eid = {arXiv:2603.17667},
        pages = {arXiv:2603.17667},
          doi = {10.48550/arXiv.2603.17667},
archivePrefix = {arXiv},
       eprint = {2603.17667},
 primaryClass = {astro-ph.GA},
       adsurl = {https://ui.adsabs.harvard.edu/abs/2026arXiv260317667M}
}

@ARTICLE{Davis2026,
       author = {{Davis}, Kelcey and {Brooks}, Madisyn and {Simons}, Raymond C. and {Trump}, Jonathan R. and {Barro}, Guillermo and {Arrabal Haro}, Pablo and {Backhaus}, Bren E. and {Cleri}, Nikko J. and {de la Vega}, Alexander and {Finkelstein}, Steven L. and {Giavalisco}, Mauro and {Grogin}, Norman A. and {Hirschmann}, Michaela and {Hutchison}, Taylor A. and {Kocevski}, Dale and {Koekemoer}, Anton M. and {Lambrides}, Erini and {Llerena}, Mario and {Lucas}, Ray A. and {Marshall}, Madeline A. and {McGrath}, Elizabeth J. and {Papovich}, Casey and {Starrs}, Aidan and {Taylor}, Anthony J. and {Upton Sanderbeck}, Phoebe R. and {Wang}, Xin and {Wuyts}, Stijn},
        title = "{OCEANS of Absorption: High-resolution NIRSpec Spectroscopy Reveals Diverse Balmer-line Absorption in Little Red Dots}",
      journal = {arXiv e-prints},
         year = 2026,
        month = may,
          eid = {arXiv:2606.00258},
        pages = {arXiv:2606.00258},
          doi = {10.48550/arXiv.2606.00258},
archivePrefix = {arXiv},
       eprint = {2606.00258},
 primaryClass = {astro-ph.GA},
       adsurl = {https://ui.adsabs.harvard.edu/abs/2026arXiv260600258D}
}

@article{Brazzini2025_antiThomson,
    author = {Brazzini, Matilde and D’Eugenio, Francesco and Maiolino, Roberto and Juodžbalis, Ignas and Ji, Xihan and Scholtz, Jan and Chang, Seok-Jun},
    title = {Ruling out dominant electron scattering in Little Red Dots’ Rosetta Stone using multiple hydrogen lines},
    journal = {\mnras: Letters},
    volume = {544},
    number = {1},
    pages = {L167-L173},
    year = {2025},
    month = {11},
    issn = {1745-3925},
    doi = {10.1093/mnrasl/slaf116},
    url = {https://doi.org/10.1093/mnrasl/slaf116},
    eprint = {https://academic.oup.com/mnrasl/article-pdf/544/1/L167/65269388/slaf116.pdf},
}

@ARTICLE{Brazzini2026_LBD,
       author = {{Brazzini}, M. and {D'Eugenio}, F. and {Maiolino}, R. and {Lyu}, J. and {DeCoursey}, C. and {{\"U}bler}, H. and {Ji}, X. and {Juod{\v{z}}balis}, I. and {Scholtz}, J. and {Jones}, G.~C. and et al.},
        title = "{The little blue and red dot Rosetta stones: Non-Gaussian broad lines, hot dust, and X-ray weakness}",
      journal = {\aap},
         year = 2026,
        month = sep,
       volume = {713},
          eid = {A332},
        pages = {A332},
          doi = {10.1051/0004-6361/202659249},
archivePrefix = {arXiv},
       eprint = {2601.22214},
 primaryClass = {astro-ph.GA},
       adsurl = {https://ui.adsabs.harvard.edu/abs/2026A&A...713A.332B}
}

@article{DEugenio2026_polarized,
       author = {{D'Eugenio}, Francesco and {Pezzulli}, Gabriele and {Maiolino}, Roberto and {Marconi}, Alessandro and {Ji}, Xihan and {Ramos Almeida}, Cristina and {Ferrara}, Andrea and {Madau}, Piero and {Lin}, Xiaojing and {Acosta-Pulido}, Jos{\'e} A. and et al.},
        title = "{Misaligned or chaotic? A strong break of axial symmetry in the local LRD J1025 revealed with VLT/FORS2 spectropolarimetry}",
      journal = {arXiv e-prints},
         year = 2026,
        month = jul,
          eid = {arXiv:2607.28715},
        pages = {arXiv:2607.28715},
          doi = {10.48550/arXiv.2607.28715},
archivePrefix = {arXiv},
       eprint = {2607.28715},
 primaryClass = {astro-ph.GA},
       adsurl = {https://ui.adsabs.harvard.edu/abs/2026arXiv260728715D}
}

@article{Madau2026,
       author = {{Madau}, Piero and {Maiolino}, Roberto and {D'Eugenio}, Francesco},
        title = "{Connecting the little dots in polarized light}",
      journal = {arXiv e-prints},
         year = 2026,
        month = sep,
          eid = {arXiv:2609.06239},
        pages = {arXiv:2609.06239},
          doi = {10.48550/arXiv.2609.06239},
archivePrefix = {arXiv},
       eprint = {2609.06239},
 primaryClass = {astro-ph.GA},
       adsurl = {https://ui.adsabs.harvard.edu/abs/2026arXiv260906239M}
}

@ARTICLE{Auer1972,
       author = {{Auer}, Lawrence H. and {van Blerkom}, David},
        title = "{Electron Scattering in Spherically Expanding Envelopes}",
      journal = {\apj},
         year = 1972,
        month = nov,
       volume = {178},
        pages = {175-182},
          doi = {10.1086/151777},
       adsurl = {https://ui.adsabs.harvard.edu/abs/1972ApJ...178..175A}
}

@article{Kaaz2026,
       author = {{Kaaz}, Nicholas and {Quataert}, Eliot and {Govreen-Segal}, Taya and {Liu}, Hanpu},
        title = "{Little Red Dots As Super-Eddington Fountain Flows}",
      journal = {arXiv e-prints},
         year = 2026,
        month = sep,
          eid = {arXiv:2609.20920},
        pages = {arXiv:2609.20920},
          doi = {10.48550/arXiv.2609.20920},
archivePrefix = {arXiv},
       eprint = {2609.20920},
 primaryClass = {astro-ph.HE},
       adsurl = {https://ui.adsabs.harvard.edu/abs/2026arXiv260920920K}
}

@ARTICLE{Torralba2026,
       author = {{Torralba}, Alberto and {Matthee}, Jorryt and {Weibel}, Andrea and {Naidu}, Rohan P. and {Ma}, Yilun and {Cloonan}, Aidan P. and {Desai}, Aayush and {de Graaff}, Anna and {Greene}, Jenny E. and {Jespersen}, Christian Kragh and et al.},
        title = "{A Black Hole Star at Cosmic Noon: Extreme Balmer Break, Photospheric Continuum, and Broad Absorption by Thick Winds in a Little Red Dot at z = 1.7}",
      journal = {\apjl},
         year = 2026,
        month = jul,
       volume = {1005},
       number = {2},
          eid = {L37},
        pages = {L37},
          doi = {10.3847/2041-8213/ae7bfd},
archivePrefix = {arXiv},
       eprint = {2603.28335},
 primaryClass = {astro-ph.GA},
       adsurl = {https://ui.adsabs.harvard.edu/abs/2026ApJ..1005L..37T}
}

@ARTICLE{Juodzbalis2024,
       author = {{Juod{\v{z}}balis}, Ignas and {Ji}, Xihan and {Maiolino}, Roberto and {D'Eugenio}, Francesco and {Scholtz}, Jan and {Risaliti}, Guido and {Fabian}, Andrew C. and {Mazzolari}, Giovanni and {Gilli}, Roberto and {Prandoni}, Isabella and {Arribas}, Santiago and {Bunker}, Andrew J. and {Carniani}, Stefano and {Charlot}, St{\'e}phane and {Curtis-Lake}, Emma and {de Graaff}, Anna and {Hainline}, Kevin and {Parlanti}, Eleonora and {Perna}, Michele and {P{\'e}rez-Gonz{\'a}lez}, Pablo G. and {Robertson}, Brant and {Tacchella}, Sandro and {{\"U}bler}, Hannah and {Williams}, Christina C. and {Willott}, Chris and {Witstok}, Joris},
        title = "{JADES - the Rosetta stone of JWST-discovered AGN: deciphering the intriguing nature of early AGN}",
      journal = {\mnras},
         year = 2024,
        month = nov,
       volume = {535},
       number = {1},
        pages = {853-873},
          doi = {10.1093/mnras/stae2367},
archivePrefix = {arXiv},
       eprint = {2407.08643},
 primaryClass = {astro-ph.GA},
       adsurl = {https://ui.adsabs.harvard.edu/abs/2024MNRAS.535..853J}
}

@ARTICLE{Kocevski2023,
       author = {{Kocevski}, Dale D. and {Onoue}, Masafusa and {Inayoshi}, Kohei and {Trump}, Jonathan R. and {Arrabal Haro}, Pablo and {Grazian}, Andrea and {Dickinson}, Mark and {Finkelstein}, Steven L. and {Kartaltepe}, Jeyhan S. and {Hirschmann}, Michaela and et al.},
        title = "{Hidden Little Monsters: Spectroscopic Identification of Low-mass, Broad-line AGNs at z > 5 with CEERS}",
      journal = {\apjl},
         year = 2023,
        month = sep,
       volume = {954},
       number = {1},
          eid = {L4},
        pages = {L4},
          doi = {10.3847/2041-8213/ace5a0},
archivePrefix = {arXiv},
       eprint = {2302.00012},
 primaryClass = {astro-ph.GA},
       adsurl = {https://ui.adsabs.harvard.edu/abs/2023ApJ...954L...4K}
}

@ARTICLE{Labbe2025,
       author = {{Labbe}, Ivo and {Greene}, Jenny E. and {Bezanson}, Rachel and {Fujimoto}, Seiji and {Furtak}, Lukas J. and {Goulding}, Andy D. and {Matthee}, Jorryt and {Naidu}, Rohan P. and {Oesch}, Pascal A. and {Atek}, Hakim and et al.},
        title = "{UNCOVER: Candidate Red Active Galactic Nuclei at 3 < z < 7 with JWST and ALMA}",
      journal = {\apj},
         year = 2025,
        month = jan,
       volume = {978},
       number = {1},
          eid = {92},
        pages = {92},
          doi = {10.3847/1538-4357/ad3551},
archivePrefix = {arXiv},
       eprint = {2306.07320},
 primaryClass = {astro-ph.GA},
       adsurl = {https://ui.adsabs.harvard.edu/abs/2025ApJ...978...92L}
}

@ARTICLE{Greene2024,
       author = {{Greene}, Jenny E. and {Labbe}, Ivo and {Goulding}, Andy D. and {Furtak}, Lukas J. and {Chemerynska}, Iryna and {Kokorev}, Vasily and {Dayal}, Pratika and {Volonteri}, Marta and {Williams}, Christina C. and {Wang}, Bingjie and {Setton}, David J. and {Burgasser}, Adam J. and {Bezanson}, Rachel and {Atek}, Hakim and {Brammer}, Gabriel and {Cutler}, Sam E. and {Feldmann}, Robert and {Fujimoto}, Seiji and {Glazebrook}, Karl and {de Graaff}, Anna and {Khullar}, Gourav and {Leja}, Joel and {Marchesini}, Danilo and {Maseda}, Michael V. and {Matthee}, Jorryt and {Miller}, Tim B. and {Naidu}, Rohan P. and {Nanayakkara}, Themiya and {Oesch}, Pascal A. and {Pan}, Richard and {Papovich}, Casey and {Price}, Sedona H. and {van Dokkum}, Pieter and {Weaver}, John R. and {Whitaker}, Katherine E. and {Zitrin}, Adi},
        title = "{UNCOVER Spectroscopy Confirms the Surprising Ubiquity of Active Galactic Nuclei in Red Sources at z > 5}",
      journal = {\apj},
         year = 2024,
        month = mar,
       volume = {964},
       number = {1},
          eid = {39},
        pages = {39},
          doi = {10.3847/1538-4357/ad1e5f},
archivePrefix = {arXiv},
       eprint = {2309.05714},
 primaryClass = {astro-ph.GA},
       adsurl = {https://ui.adsabs.harvard.edu/abs/2024ApJ...964...39G}
}

@ARTICLE{Kokorev2024,
       author = {{Kokorev}, Vasily and {Caputi}, Karina I. and {Greene}, Jenny E. and {Dayal}, Pratika and {Trebitsch}, Maxime and {Cutler}, Sam E. and {Fujimoto}, Seiji and {Labb{\'e}}, Ivo and {Miller}, Tim B. and {Iani}, Edoardo and et al.},
        title = "{A Census of Photometrically Selected Little Red Dots at 4 < z < 9 in JWST Blank Fields}",
      journal = {\apj},
         year = 2024,
        month = jun,
       volume = {968},
       number = {1},
          eid = {38},
        pages = {38},
          doi = {10.3847/1538-4357/ad4265},
archivePrefix = {arXiv},
       eprint = {2401.09981},
 primaryClass = {astro-ph.GA},
       adsurl = {https://ui.adsabs.harvard.edu/abs/2024ApJ...968...38K}
}

@ARTICLE{Greene2026,
       author = {{Greene}, Jenny E. and {Setton}, David J. and {Furtak}, Lukas J. and {Naidu}, Rohan P. and {Volonteri}, Marta and {Dayal}, Pratika and {Labbe}, Ivo and {van Dokkum}, Pieter and {Bezanson}, Rachel and {Brammer}, Gabriel and et al.},
        title = "{What You See Is What You Get: Empirically Measured Bolometric Luminosities of Little Red Dots}",
      journal = {\apj},
         year = 2026,
        month = jan,
       volume = {996},
       number = {2},
          eid = {129},
        pages = {129},
          doi = {10.3847/1538-4357/ae1836},
archivePrefix = {arXiv},
       eprint = {2509.05434},
 primaryClass = {astro-ph.GA},
       adsurl = {https://ui.adsabs.harvard.edu/abs/2026ApJ...996..129G}
}

@ARTICLE{Akins2025,
       author = {{Akins}, Hollis B. and {Casey}, Caitlin M. and {Lambrides}, Erini and {Allen}, Natalie and {Andika}, Irham T. and {Brinch}, Malte and {Champagne}, Jaclyn B. and {Cooper}, Olivia and {Ding}, Xuheng and {Drakos}, Nicole E. and {Faisst}, Andreas and {Finkelstein}, Steven L. and {Franco}, Maximilien and {Fujimoto}, Seiji and {Gentile}, Fabrizio and {Gillman}, Steven and {Gozaliasl}, Ghassem and {Harish}, Santosh and {Hayward}, Christopher C. and {Hirschmann}, Michaela and {Ilbert}, Olivier and {Kartaltepe}, Jeyhan S. and {Kocevski}, Dale D. and {Koekemoer}, Anton M. and {Kokorev}, Vasily and {Liu}, Daizhong and {Long}, Arianna S. and {McCracken}, Henry Joy and {McKinney}, Jed and {Onoue}, Masafusa and {Paquereau}, Louise and {Renzini}, Alvio and {Rhodes}, Jason and {Robertson}, Brant E. and {Shuntov}, Marko and {Silverman}, John D. and {Tanaka}, Takumi S. and {Toft}, Sune and {Trakhtenbrot}, Benny and {Valentino}, Francesco and {Zavala}, Jorge},
        title = "{COSMOS-Web: The Overabundance and Physical Nature of ``Little Red Dots''{\textemdash}Implications for Early Galaxy and SMBH Assembly}",
      journal = {\apj},
         year = 2025,
        month = sep,
       volume = {991},
       number = {1},
          eid = {37},
        pages = {37},
          doi = {10.3847/1538-4357/ade984},
archivePrefix = {arXiv},
       eprint = {2406.10341},
 primaryClass = {astro-ph.GA},
       adsurl = {https://ui.adsabs.harvard.edu/abs/2025ApJ...991...37A}
}

@ARTICLE{Maiolino2025_Xray,
       author = {{Maiolino}, Roberto and {Risaliti}, Guido and {Signorini}, Matilde and {Trefoloni}, Bartolomeo and {Juod{\v{z}}balis}, Ignas and {Scholtz}, Jan and {{\"U}bler}, Hannah and {D'Eugenio}, Francesco and {Carniani}, Stefano and {Fabian}, Andy and et al.},
        title = "{JWST meets Chandra: a large population of Compton thick, feedback-free, and intrinsically X-ray weak AGN, with a sprinkle of SNe}",
      journal = {\mnras},
         year = 2025,
        month = apr,
       volume = {538},
       number = {3},
        pages = {1921-1943},
          doi = {10.1093/mnras/staf359},
archivePrefix = {arXiv},
       eprint = {2405.00504},
 primaryClass = {astro-ph.GA},
       adsurl = {https://ui.adsabs.harvard.edu/abs/2025MNRAS.538.1921M}
}

@ARTICLE{Yue2024,
       author = {{Yue}, Minghao and {Eilers}, Anna-Christina and {Ananna}, Tonima Tasnim and {Panagiotou}, Christos and {Kara}, Erin and {Miyaji}, Takamitsu},
        title = "{Stacking X-Ray Observations of ``Little Red Dots'': Implications for Their Active Galactic Nucleus Properties}",
      journal = {\apjl},
         year = 2024,
        month = oct,
       volume = {974},
       number = {2},
          eid = {L26},
        pages = {L26},
          doi = {10.3847/2041-8213/ad7eba},
archivePrefix = {arXiv},
       eprint = {2404.13290},
 primaryClass = {astro-ph.GA},
       adsurl = {https://ui.adsabs.harvard.edu/abs/2024ApJ...974L..26Y}
}

@ARTICLE{Ananna2024,
       author = {{Ananna}, Tonima Tasnim and {Bogd{\'a}n}, {\'A}kos and {Kov{\'a}cs}, Orsolya E. and {Natarajan}, Priyamvada and {Hickox}, Ryan C.},
        title = "{X-Ray View of Little Red Dots: Do They Host Supermassive Black Holes?}",
      journal = {\apjl},
         year = 2024,
        month = jul,
       volume = {969},
       number = {1},
          eid = {L18},
        pages = {L18},
          doi = {10.3847/2041-8213/ad5669},
archivePrefix = {arXiv},
       eprint = {2404.19010},
 primaryClass = {astro-ph.GA},
       adsurl = {https://ui.adsabs.harvard.edu/abs/2024ApJ...969L..18A}
}

@ARTICLE{Williams2024_ALMA,
       author = {{Williams}, Christina C. and {Alberts}, Stacey and {Ji}, Zhiyuan and {Hainline}, Kevin N. and {Lyu}, Jianwei and {Rieke}, George and {Endsley}, Ryan and {Suess}, Katherine A. and {Sun}, Fengwu and {Johnson}, Benjamin D. and et al.},
        title = "{The Galaxies Missed by Hubble and ALMA: The Contribution of Extremely Red Galaxies to the Cosmic Census at 3 < z < 8}",
      journal = {\apj},
         year = 2024,
        month = jun,
       volume = {968},
       number = {1},
          eid = {34},
        pages = {34},
          doi = {10.3847/1538-4357/ad3f17},
archivePrefix = {arXiv},
       eprint = {2311.07483},
 primaryClass = {astro-ph.GA},
       adsurl = {https://ui.adsabs.harvard.edu/abs/2024ApJ...968...34W}
}

@ARTICLE{Casey2024,
       author = {{Casey}, Caitlin M. and {Akins}, Hollis B. and {Kokorev}, Vasily and {McKinney}, Jed and {Cooper}, Olivia R. and {Long}, Arianna S. and {Franco}, Maximilien and {Manning}, Sinclaire M.},
        title = "{Dust in Little Red Dots}",
      journal = {\apjl},
         year = 2024,
        month = nov,
       volume = {975},
       number = {1},
          eid = {L4},
        pages = {L4},
          doi = {10.3847/2041-8213/ad7ba7},
archivePrefix = {arXiv},
       eprint = {2407.05094},
 primaryClass = {astro-ph.GA},
       adsurl = {https://ui.adsabs.harvard.edu/abs/2024ApJ...975L...4C}
}

@ARTICLE{Setton2025_dust,
       author = {{Setton}, David J. and {Greene}, Jenny E. and {Spilker}, Justin S. and {Williams}, Christina C. and {Labb{\'e}}, Ivo and {Ma}, Yilun and {Wang}, Bingjie and {Whitaker}, Katherine E. and {Leja}, Joel and {de Graaff}, Anna and et al.},
        title = "{A Confirmed Deficit of Hot and Cold Dust Emission in the Most Luminous Little Red Dots}",
      journal = {\apjl},
         year = 2025,
        month = sep,
       volume = {991},
       number = {1},
          eid = {L10},
        pages = {L10},
          doi = {10.3847/2041-8213/ade78b},
archivePrefix = {arXiv},
       eprint = {2503.02059},
 primaryClass = {astro-ph.GA},
       adsurl = {https://ui.adsabs.harvard.edu/abs/2025ApJ...991L..10S}
}

@ARTICLE{Casey2025,
       author = {{Casey}, Caitlin M. and {Akins}, Hollis B. and {Finkelstein}, Steven L. and {Franco}, Maximilien and {Fujimoto}, Seiji and {Liu}, Daizhong and {Long}, Arianna S. and {Magdis}, Georgios and {Manning}, Sinclaire M. and {McKinney}, Jed and et al.},
        title = "{An Upper Limit of {}10$^{6}$ M$_{{\ensuremath{\odot}}}$ in Dust from ALMA Observations in 60 Little Red Dots}",
      journal = {\apjl},
         year = 2025,
        month = sep,
       volume = {990},
       number = {2},
          eid = {L61},
        pages = {L61},
          doi = {10.3847/2041-8213/adfa91},
archivePrefix = {arXiv},
       eprint = {2505.18873},
 primaryClass = {astro-ph.GA},
       adsurl = {https://ui.adsabs.harvard.edu/abs/2025ApJ...990L..61C}
}

@ARTICLE{Perger2025,
       author = {{Perger}, K. and {Fogasy}, J. and {Frey}, S. and {Gab{\'a}nyi}, K. {\'E}.},
        title = "{Deep silence: Radio properties of little red dots}",
      journal = {\aap},
         year = 2025,
        month = jan,
       volume = {693},
          eid = {L2},
        pages = {L2},
          doi = {10.1051/0004-6361/202452422},
archivePrefix = {arXiv},
       eprint = {2411.19518},
 primaryClass = {astro-ph.GA},
       adsurl = {https://ui.adsabs.harvard.edu/abs/2025A&A...693L...2P}
}

@ARTICLE{Mazzolari2026,
       author = {{Mazzolari}, G. and {Gilli}, R. and {Maiolino}, R. and {Prandoni}, I. and {Delvecchio}, I. and {Norman}, C. and {Jim{\'e}nez-Andrade}, E.~F. and {Belladitta}, S. and {Vito}, F. and {Momjian}, E. and et al.},
        title = "{The radio properties of the JWST-discovered AGN}",
      journal = {\aap},
         year = 2026,
        month = feb,
       volume = {706},
          eid = {A372},
        pages = {A372},
          doi = {10.1051/0004-6361/202453317},
archivePrefix = {arXiv},
       eprint = {2412.04224},
 primaryClass = {astro-ph.GA},
       adsurl = {https://ui.adsabs.harvard.edu/abs/2026A&A...706A.372M}
}

@ARTICLE{Gloudenmans2025,
       author = {{Gloudemans}, Anniek J. and {Duncan}, Kenneth J. and {Eilers}, Anna-Christina and {Farina}, Emanuele Paolo and {Harikane}, Yuichi and {Inayoshi}, Kohei and {Lambrides}, Erini and {Vardoulaki}, Eleni},
        title = "{Another Piece to the Puzzle: Radio Detection of a JWST-detected Active Galactic Nucleus Candidate}",
      journal = {\apj},
         year = 2025,
        month = jun,
       volume = {986},
       number = {2},
          eid = {130},
        pages = {130},
          doi = {10.3847/1538-4357/adddb9},
archivePrefix = {arXiv},
       eprint = {2501.04912},
 primaryClass = {astro-ph.GA},
       adsurl = {https://ui.adsabs.harvard.edu/abs/2025ApJ...986..130G}
}

@ARTICLE{InayoshiMaiolino2025,
       author = {{Inayoshi}, Kohei and {Maiolino}, Roberto},
        title = "{Extremely Dense Gas around Little Red Dots and High-redshift Active Galactic Nuclei: A Nonstellar Origin of the Balmer Break and Absorption Features}",
      journal = {\apjl},
         year = 2025,
        month = feb,
       volume = {980},
       number = {2},
          eid = {L27},
        pages = {L27},
          doi = {10.3847/2041-8213/adaebd},
archivePrefix = {arXiv},
       eprint = {2409.07805},
 primaryClass = {astro-ph.GA},
       adsurl = {https://ui.adsabs.harvard.edu/abs/2025ApJ...980L..27I}
}

@ARTICLE{Liu2025,
       author = {{Liu}, Hanpu and {Jiang}, Yan-Fei and {Quataert}, Eliot and {Greene}, Jenny E. and {Ma}, Yilun},
        title = "{The Balmer Break and Optical Continuum of Little Red Dots from Super-Eddington Accretion}",
      journal = {\apj},
         year = 2025,
        month = nov,
       volume = {994},
       number = {1},
          eid = {113},
        pages = {113},
          doi = {10.3847/1538-4357/ae0c19},
archivePrefix = {arXiv},
       eprint = {2507.07190},
 primaryClass = {astro-ph.GA},
       adsurl = {https://ui.adsabs.harvard.edu/abs/2025ApJ...994..113L}
}

@ARTICLE{Dekel2026,
       author = {{Dekel}, Avishai and {Dutta Chowdhury}, Dhruba and {Lapiner}, Sharon and {Yao}, Zhiyuan and {Gilbaum}, Shmuel and {Ceverino}, Daniel and {Primack}, Joel and {Somerville}, Rachel and {Teyssier}, Romain},
        title = "{From Feedback-free Star Clusters to Little Red Dots via Compaction}",
      journal = {\apj},
         year = 2026,
        month = oct,
       volume = {1010},
       number = {2},
          eid = {208},
        pages = {208},
          doi = {10.3847/1538-4357/aea145},
archivePrefix = {arXiv},
       eprint = {2511.07578},
 primaryClass = {astro-ph.GA},
       adsurl = {https://ui.adsabs.harvard.edu/abs/2026ApJ..1010..208D}
}

@ARTICLE{Chisholm2026,
       author = {{Chisholm}, John and {Berg}, Danielle A. and {Boylan-Kolchin}, Michael and {de Graaff}, Anna and {Furtak}, Lukas J. and {Kokorev}, Vasily and {Matthee}, Jorryt and {Mu{\~n}oz}, Julian B. and {Naidu}, Rohan P. and {Sander}, Andreas A.~C.},
        title = "{Little Red Dots as Globular Clusters in Formation}",
      journal = {\apjl},
         year = 2026,
        month = jun,
       volume = {1004},
       number = {1},
          eid = {L4},
        pages = {L4},
          doi = {10.3847/2041-8213/ae6dae},
archivePrefix = {arXiv},
       eprint = {2602.15935},
 primaryClass = {astro-ph.GA},
       adsurl = {https://ui.adsabs.harvard.edu/abs/2026ApJ..1004L...4C}
}

@article{PerezGonzalez2026,
       author = {{P{\'e}rez-Gonz{\'a}lez}, Pablo G. and {Barro}, Guillermo and {Carniani}, Stefano and {D'Eugenio}, Francesco and {Rieke}, George H. and {Tripodi}, Roberta and {Bunker}, Andrew J. and {Ji}, Xihan and {Marques-Chaves}, Rui and {Schaerer}, Daniel and et al.},
        title = "{Little Red Dots: One Photometric Tag Concealing Diverse Spectroscopic Flavors of Massive Star Formation and Black Hole Activity}",
      journal = {arXiv e-prints},
         year = 2026,
        month = feb,
          eid = {arXiv:2602.20247},
        pages = {arXiv:2602.20247},
          doi = {10.48550/arXiv.2602.20247},
archivePrefix = {arXiv},
       eprint = {2602.20247},
 primaryClass = {astro-ph.GA},
       adsurl = {https://ui.adsabs.harvard.edu/abs/2026arXiv260220247P}
}

@article{Barro2024,
doi = {10.3847/1538-4357/ad167e},
url = {https://doi.org/10.3847/1538-4357/ad167e},
year = {2024},
month = {mar},
publisher = {The American Astronomical Society},
volume = {963},
number = {2},
pages = {128},
author = {Barro, Guillermo and Pérez-González, Pablo G. and Kocevski, Dale D. and McGrath, Elizabeth J. and Trump, Jonathan R. and Simons, Raymond C. and Somerville, Rachel S. and Yung, L. Y. Aaron and Arrabal Haro, Pablo and Akins, Hollis B. and Bagley, Michaela B. and Cleri, Nikko J. and Costantin, Luca and Davis, Kelcey and Dickinson, Mark and Finkelstein, Steve L. and Giavalisco, Mauro and Gómez-Guijarro, Carlos and Hathi, Nimish P. and Hirschmann, Michaela and Holwerda, Benne W. and Huertas-Company, Marc and Kartaltepe, Jeyhan S. and Koekemoer, Anton M. and Lucas, Ray A. and Papovich, Casey and Pirzkal, Nor and Seillé, Lise-Marie and Tacchella, Sandro and Wuyts, Stijn and Wilkins, Stephen M. and de la Vega, Alexander and Yang, Guang and Zavala, Jorge A.},
title = {Extremely Red Galaxies at z = 5–9 with MIRI and NIRSpec: Dusty Galaxies or Obscured Active Galactic Nuclei?},
journal = {\apj}
}

@ARTICLE{Juodzbalis2026_directmass,
       author = {{Juod{\v{z}}balis}, Ignas and {Marconcini}, Cosimo and {D'Eugenio}, Francesco and {Maiolino}, Roberto and {Marconi}, Alessandro and {{\"U}bler}, Hannah and {Scholtz}, Jan and {Ji}, Xihan and {Jones}, Gareth C. and {Perna}, Michele and {Arribas}, Santiago and {Bennett}, Jake S. and {Bromm}, Volker and {Bunker}, Andrew J. and {Carniani}, Stefano and {Charlot}, St{\'e}phane and {Cresci}, Giovanni and {Dayal}, Pratika and {Egami}, Eiichi and {Fabian}, Andrew and {Inayoshi}, Kohei and {Isobe}, Yuki and {Ivey}, Lucy R. and {Koudmani}, Sophie and {Laporte}, Nicolas and {Liu}, Boyuan and {Lyu}, Jianwei and {Mazzolari}, Giovanni and {Monty}, Stephanie and {Parlanti}, Eleonora and {P{\'e}rez-Gonz{\'a}lez}, Pablo G. and {Robertson}, Brant and {Schneider}, Raffaella and {Sijacki}, Debora and {Tacchella}, Sandro and {Trinca}, Alessandro and {Valiante}, Rosa and {Volonteri}, Marta and {Witstok}, Joris and {Zhang}, Saiyang},
        title = "{A direct black-hole mass measurement in a little red dot at high redshift}",
      journal = {\nat},
         year = 2026,
        month = may,
       volume = {653},
       number = {8116},
        pages = {1017-1021},
          doi = {10.1038/s41586-026-10579-4},
archivePrefix = {arXiv},
       eprint = {2508.21748},
 primaryClass = {astro-ph.GA},
       adsurl = {https://ui.adsabs.harvard.edu/abs/2026Natur.653.1017J}
}

@ARTICLE{deGraaff2025correlations,
       author = {{de Graaff}, Anna and {Hviding}, Raphael E. and {Naidu}, Rohan P. and {Greene}, Jenny E. and {Miller}, Tim B. and {Leja}, Joel and {Matthee}, Jorryt and {Brammer}, Gabriel and {Katz}, Harley and {Bezanson}, Rachel and {Boogaard}, Leindert A. and {Bose}, Sownak and {Chisholm}, John and {Cleri}, Nikko J. and {Dayal}, Pratika and {Feldmann}, Robert and {Fudamoto}, Yoshinobu and {Fujimoto}, Seiji and {Furtak}, Lukas J. and {Glazebrook}, Karl and {Gottumukkala}, Rashmi and {Heintz}, Kasper E. and {Kokorev}, Vasily and {Labbe}, Ivo and {Maseda}, Michael V. and {McConachie}, Ian and {Nanayakkara}, Themiya and {Nelson}, Erica and {Nowaczyk}, Przemys{\l}aw and {Oesch}, Pascal A. and {Rix}, Hans-Walter and {Setton}, David J. and {Torralba}, Alberto and {Walter}, Fabian and {Wang}, Bingjie and {Weibel}, Andrea and {van der Wel}, Arjen},
        title = "{Little red dots host black hole stars: a unified family of gas-reddened AGN revealed by JWST/NIRSpec spectroscopy}",
      journal = {\mnras},
         year = 2026,
        month = sep,
       volume = {551},
       number = {3},
          eid = {stag1567},
        pages = {stag1567},
          doi = {10.1093/mnras/stag1567},
          archivePrefix = {arXiv},
       eprint = {2511.21820},
 primaryClass = {astro-ph.GA},
       adsurl = {https://ui.adsabs.harvard.edu/abs/2026MNRAS.551g1567D}
}

@ARTICLE{Ma2026,
       author = {{Ma}, Yilun and {Greene}, Jenny E. and {Setton}, David J. and {Goulding}, Andy D. and {Annunziatella}, Marianna and {Fan}, Xiaohui and {Kokorev}, Vasily and {Labbe}, Ivo and {Li}, Jiaxuan and {Lin}, Xiaojing and et al.},
        title = "{Counting Little Red Dots at z < 4 with Ground-based Surveys and Spectroscopic Follow-up}",
      journal = {\apj},
         year = 2026,
        month = mar,
       volume = {1000},
       number = {1},
          eid = {59},
        pages = {59},
          doi = {10.3847/1538-4357/ae4596},
archivePrefix = {arXiv},
       eprint = {2504.08032},
 primaryClass = {astro-ph.GA},
       adsurl = {https://ui.adsabs.harvard.edu/abs/2026ApJ..1000...59M}
}

@ARTICLE{Lin2026_LRD2,
       author = {{Lin}, Xiaojing and {Fan}, Xiaohui and {Cai}, Zheng and {Liu}, Yichen and {Sun}, Fengwu and {Bian}, Fuyan and {Li}, Mingyu and {Mao}, Junjie and {Greene}, Jenny E. and {Liu}, Hanpu and et al.},
        title = "{(LRDs)$^{2}$: The Low-ReDshift Little Red Dots Survey. II. DESI DR1 Sample}",
      journal = {\apj},
         year = 2026,
        month = nov,
       volume = {1012},
       number = {1},
          eid = {75},
        pages = {75},
          doi = {10.3847/1538-4357/aeac19},
archivePrefix = {arXiv},
       eprint = {2605.21574},
 primaryClass = {astro-ph.GA},
       adsurl = {https://scixplorer.org/abs/2026ApJ..1012...75L}
}

@ARTICLE{Naidu2026,
       author = {{Naidu}, Rohan P. and {Matthee}, Jorryt and {Katz}, Harley and {de Graaff}, Anna and {Oesch}, Pascal A. and {Smith}, Aaron and {Greene}, Jenny E. and {Brammer}, Gabriel and {Weibel}, Andrea and {Hviding}, Raphael and {Chisholm}, John and {Labb{\'e}}, Ivo and {Simcoe}, Robert A. and {Witten}, Callum and {Sun}, Wendy Q. and {Atek}, Hakim and {Baggen}, Josephine F.~W. and {Belli}, Sirio and {Bezanson}, Rachel and {Boogaard}, Leindert A. and {Bose}, Sownak and {Bouwens}, Rychard J. and {Covelo-Paz}, Alba and {Dayal}, Pratika and {Fudamoto}, Yoshinobu and {Furtak}, Lukas J. and {Giovinazzo}, Emma and {Goulding}, Andy and {Gronke}, Max and {Heintz}, Kasper E. and {Hirschmann}, Michaela and {Illingworth}, Garth and {Inoue}, Akio K. and {Johnson}, Benjamin D. and {Leja}, Joel and {Leonova}, Ecaterina and {McConachie}, Ian and {Maseda}, Michael V. and {Natarajan}, Priyamvada and {Nelson}, Erica and {Setton}, David J. and {Shivaei}, Irene and {Sobral}, David and {Stefanon}, Mauro and {Tacchella}, Sandro and {Toft}, Sune and {Torralba}, Alberto and {van Dokkum}, Pieter and {van der Wel}, Arjen and {Volonteri}, Marta and {Walter}, Fabian and {Wang}, Bingjie and {Watson}, Darach and {Whitaker}, Katherine},
        title = "{A gas-enshrouded and gas-reddened black hole at cosmic dawn}",
      journal = {\nat},
         year = 2026,
        month = aug,
       volume = {656},
       number = {8127},
        pages = {329-333},
          doi = {10.1038/s41586-026-10846-4},
archivePrefix = {arXiv},
       eprint = {2503.16596},
 primaryClass = {astro-ph.GA},
       adsurl = {https://ui.adsabs.harvard.edu/abs/2026Natur.656..329N}
}

@ARTICLE{Judez2026,
       author = {{Jude{\v{z}}}, Jon and {Tripodi}, Roberta and {Martis}, Nicholas S. and {Brada{\v{c}}}, Maru{\v{s}}a and {M{\'e}rida}, Rosa M. and {Willott}, Chris J. and {Desprez}, Guillaume and {Pirc Jev{\v{s}}enak}, Vesna and {Asada}, Yoshihisa and {Rihtar{\v{s}}i{\v{c}}}, Gregor and et al.},
        title = "{A Supermagnified Little Red Dot with a Resolved Host}",
      journal = {arXiv e-prints},
         year = 2026,
        month = oct,
          eid = {arXiv:2611.00202},
        pages = {arXiv:2611.00202},
          doi = {10.48550/arXiv.2611.00202},
archivePrefix = {arXiv},
       eprint = {2611.00202},
 primaryClass = {astro-ph.GA},
       adsurl = {https://ui.adsabs.harvard.edu/abs/2026arXiv261100202J}
}

@ARTICLE{NandalLoeb2026,
       author = {{Nandal}, Devesh and {Loeb}, Abraham},
        title = "{Supermassive Stars Match the Spectral Signatures of JWST's Little Red Dots}",
      journal = {\apj},
         year = 2026,
        month = feb,
       volume = {998},
       number = {1},
          eid = {124},
        pages = {124},
          doi = {10.3847/1538-4357/ae32f3},
archivePrefix = {arXiv},
       eprint = {2507.12618},
 primaryClass = {astro-ph.GA},
       adsurl = {https://ui.adsabs.harvard.edu/abs/2026ApJ...998..124N}
}
\bibliographystyle{aasjournalv7}

\end{document}